\documentclass[11pt]{article}

\usepackage[T1]{fontenc}
\usepackage[utf8]{inputenc}
\usepackage{lmodern}
\usepackage{amsmath,amssymb,amsthm}
\usepackage{newunicodechar}
\usepackage{fancyvrb}
\usepackage{booktabs}
\usepackage{array}
\usepackage{longtable}
\usepackage{enumitem}
\usepackage[dvipsnames]{xcolor}
\usepackage{tikz}
\usetikzlibrary{positioning,arrows.meta}
\usepackage[a4paper,margin=1in]{geometry}
\usepackage{xurl}
\usepackage[colorlinks=true,linkcolor=black,citecolor=black,urlcolor=blue!50!black]{hyperref}

\newif\ifdraftbanner
\draftbannerfalse  
\newcounter{todocount}

\AtEndDocument{\typeout{TODO-COUNT: \arabic{todocount}}}

\newcommand{\R}{\mathbb{R}}
\newcommand{\N}{\mathbb{N}}
\newcommand{\Rpos}{\mathbb{R}^{d}_{>0}}
\newcommand{\C}{\mathcal{C}}
\newcommand{\lean}[1]{\texttt{#1}}
\newcommand{\leanpath}[1]{\nolinkurl{#1}}  

\newunicodechar{ℝ}{\ensuremath{\mathbb{R}}}
\newunicodechar{ℕ}{\ensuremath{\mathbb{N}}}
\newunicodechar{∀}{\ensuremath{\forall}}
\newunicodechar{∃}{\ensuremath{\exists}}
\newunicodechar{→}{\ensuremath{\to}}
\newunicodechar{↔}{\ensuremath{\leftrightarrow}}
\newunicodechar{∧}{\ensuremath{\wedge}}
\newunicodechar{∨}{\ensuremath{\vee}}
\newunicodechar{¬}{\ensuremath{\neg}}
\newunicodechar{∈}{\ensuremath{\in}}
\newunicodechar{≠}{\ensuremath{\neq}}
\newunicodechar{≤}{\ensuremath{\le}}
\newunicodechar{≥}{\ensuremath{\ge}}
\newunicodechar{κ}{\ensuremath{\kappa}}
\newunicodechar{δ}{\ensuremath{\delta}}
\newunicodechar{ε}{\ensuremath{\varepsilon}}
\newunicodechar{η}{\ensuremath{\eta}}
\newunicodechar{∑}{\ensuremath{\Sigma}}
\newunicodechar{₀}{\ensuremath{_0}}
\newunicodechar{⟨}{\ensuremath{\langle}}
\newunicodechar{⟩}{\ensuremath{\rangle}}
\newunicodechar{‖}{\ensuremath{\|}}

\theoremstyle{plain}
\newtheorem{theorem}{Theorem}[section]
\newtheorem{lemma}[theorem]{Lemma}
\newtheorem{proposition}[theorem]{Proposition}
\newtheorem{corollary}[theorem]{Corollary}
\theoremstyle{definition}
\newtheorem{definition}[theorem]{Definition}
\newtheorem{example}[theorem]{Example}
\theoremstyle{remark}
\newtheorem{remark}[theorem]{Remark}

\RecustomVerbatimEnvironment{Verbatim}{Verbatim}{fontsize=\small,frame=single,framesep=6pt}

\hypersetup{
  pdftitle={Global Convergence of Weakly Reversible Deficiency Zero Mass Action Systems},
  pdfauthor={Jiangtao Liu, Pengtao Huang},
  pdfkeywords={deficiency zero theorem, global attractor conjecture, mass-action kinetics, complex balance, Lean, formal verification}
}

\title{Global Convergence of Weakly Reversible Deficiency Zero Mass Action Systems}
\author{Jiangtao Liu\thanks{These authors contributed equally to this work and are joint first authors.}\\
  Jiangxi Agricultural University, Nanchang, China
  \and Pengtao Huang\footnotemark[1]\\ Xiamen University, Xiamen, China}
\date{December 2026}

\begin{document}
\emergencystretch=2em
\maketitle

\begin{abstract}
We give a proof that, for every weakly reversible mass-action system of deficiency zero and every
choice of positive rate constants, the stoichiometric compatibility class of each positive initial state
contains exactly one positive equilibrium, a solution from that state exists for all forward time, every
such solution converges to the equilibrium, and the equilibrium is asymptotically stable relative to its
class, together with a Lean~4 formalization of these statements. The deficiency zero
theorem of Horn, Jackson and Feinberg gives a complex-balanced equilibrium, and the global attractor
theorem for complex-balanced systems, in the machine-checked form of Shah and Guo built on work of
OpenAI and BitMiracle AI Lab, gives convergence.
Deficiency zero enters through one linear-algebraic fact: it makes the row space of the stoichiometric
matrix equal to that of the incidence matrix, so that a positive kernel vector of the weighted graph
Laplacian, given by weak reversibility, is realized after rescaling on each linkage class by the
monomials of a positive state. The
Horn--Jackson function then decreases along trajectories and is stationary exactly at the positive
equilibria, which are unique in each class, and a bounded-speed descent argument places every cluster
point of a persistent trajectory among them. The formal proof connects two independent Lean libraries,
crnt-lean and the Shah--Guo development, through a translation of networks that preserves weak
reversibility, the stoichiometric subspace and the vector field, and carries a positive complex-balanced
state from the first to the second. Only this connection is new: the mathematics is known, and crnt-lean
contains the ingredients of the same conclusions in its own setting. The resulting
theorems are checked by the Lean kernel and depend only on Lean's three standard axioms.
\end{abstract}

\textit{ACM class.} F.4.1.

\section{Introduction}\label{sec:intro}

Chemical reaction network theory asks what the graph of a reaction network alone implies about its
dynamics. Fix $d$ species. A \emph{complex} is a vector $y \in \N^d$, a reaction $y \to y'$ turns
complex $y$ into complex $y'$, and under mass-action kinetics with rate constants $\kappa > 0$ the
concentrations $x \in \Rpos$ evolve by
\begin{equation}\label{eq:ma}
  \dot x = f_\kappa(x) = \sum_{y \to y'} \kappa_{y \to y'}\, x^{y}\,(y' - y),
  \qquad x^{y} = \prod_{i=1}^{d} x_i^{y_i}.
\end{equation}
A solution starting at $x_0$ stays in the \emph{stoichiometric compatibility class} $x_0 + S$, where
$S = \operatorname{span}\{y' - y\}$.

The deficiency zero theorem is the founding result of the theory \cite{HJ72,Horn72,Feinberg72,Feinberg87,Feinberg19}.
For a network with $n$ complexes, $\ell$ linkage classes and $s = \dim S$, the \emph{deficiency} is
$\delta = n - \ell - s \ge 0$. If the network is weakly reversible and $\delta = 0$, then for every choice
of positive rate constants the system is \emph{complex balanced}, each positive compatibility class
contains exactly one positive equilibrium, and that equilibrium is locally asymptotically stable relative
to its class. The proof uses the Horn--Jackson entropy function, which decreases along trajectories.

Whether such an equilibrium attracts \emph{every} positive trajectory in its class is a different
question. For complex-balanced systems it is Horn's Global Attractor Conjecture \cite{Horn74,CDSS09}.
The entropy function does not by itself exclude trajectories that approach the boundary of the
positive orthant \cite{SM00}. Many special cases were proved \cite{Anderson11,GMS14,Pantea12,CNP13,Wiuf26},
and Craciun proposed a proof of the general case \cite{Craciun15}. Three Lean developments released in
2026 give a machine-checked route to the conjecture: OpenAI proved boundedness and persistence of
weakly reversible mass-action systems \cite{OpenAIPersistence}, BitMiracle AI Lab derived global
convergence for detailed-balanced systems \cite{BitMiracle26}, and Shah and Guo extended this to all
complex-balanced systems \cite{ShahGuo26}.

Given the global attractor theorem for complex-balanced systems, global convergence for weakly
reversible deficiency-zero systems follows at once, and the deduction is well known: OpenAI's paper
states it in Remark~3.5 of \cite{OpenAIPersistence}, citing Feinberg's lectures
\cite[Corollary~5.10]{Feinberg79}. The result we prove is the following.

\begin{theorem}[Main theorem]\label{thm:main}
Let $N$ be a finite mass-action reaction network on $d$ species that is weakly reversible and has
deficiency zero, and let $\kappa$ be any choice of positive rate constants. Then for every
$x_0 \in \Rpos$:
\begin{enumerate}[label=(\roman*)]
\item the set $(x_0 + S) \cap \Rpos$ contains exactly one equilibrium $\bar x$ of \eqref{eq:ma};
\item there is a solution of \eqref{eq:ma} starting at $x_0$ and defined for all $t \ge 0$;
\item every such solution converges to $\bar x$ as $t \to \infty$.
\end{enumerate}
\end{theorem}

The hypotheses are structural: weak reversibility and deficiency zero depend only on the network, that
is, on its complexes and reactions, and not on the rate constants, and no complex-balanced state needs
to be supplied. Section~\ref{sec:statement} states the
theorem precisely, in the conventions of the Lean statement, and Corollary~\ref{cor:stability} adds
that the equilibrium is asymptotically stable relative to its class.

\paragraph{Contributions.}
\begin{enumerate}[label=(\arabic*),leftmargin=2em]
\item A Lean~4 theorem \cite{Lean4,Mathlib} that states Theorem~\ref{thm:main} with the hypotheses
  above and nothing else, obtained by connecting \texttt{crnt-lean} and the Shah--Guo development
  through a bridge (Section~\ref{sec:bridge}): a translation of Shah--Guo networks and rate constants
  into \texttt{crnt-lean}, proofs that the two libraries' notions of weak reversibility, mass-action
  vector field and stoichiometric subspace agree under it, and a proof that a positive state at which
  the translated network is complex balanced in the sense of \texttt{crnt-lean} is complex balanced in
  the sense of Shah and Guo. The last statement goes in one direction, the one the proof needs. The
  bridge is not specific to deficiency zero: any result of \texttt{crnt-lean} that produces a positive
  complex-balanced state of the translated network at the given rates can be passed to the global
  attractor theorem the same way.
\item Lean proofs that every positive equilibrium of a complex-balanced system is Lyapunov stable with
  respect to all positive initial states and asymptotically stable relative to its class, and, through
  the bridge, Corollary~\ref{cor:stability}; and an application of the main theorem to a cycle with
  arbitrary rate constants. The formal statements quantify over all global forward solutions.
\item A complete written proof of Theorem~\ref{thm:main} and Corollary~\ref{cor:stability}, assembled
  into one chain in which every numbered step is matched with Lean declarations (Table~\ref{tab:corr}),
  which in a few cases cover it only in part or inside a larger proof. The deficiency zero step (Section~\ref{sec:step-cb}) follows the formal
  proof in \texttt{crnt-lean} \cite{CRNTLean}, and the convergence steps (Sections~\ref{sec:step-persist}
  and~\ref{sec:step-hj}) follow the formal proof of Shah and Guo \cite{ShahGuo26}. The boundedness and
  persistence theorem of OpenAI \cite{OpenAIPersistence} is the one ingredient we state without proof.
  None of these arguments is new; the point is to have them in one place, in the notation of the formal
  statement. Section~\ref{sec:formal} gives the correspondence with the paper and the reproducible
  build.
\end{enumerate}

\paragraph{Relation to previous work.}
Existence and uniqueness of a positive equilibrium in each class and its local asymptotic stability are
the classical deficiency zero theorem \cite{HJ72,Horn72,Feinberg72,Feinberg87}, and global convergence
is covered by Craciun's proposed proof of the global attractor conjecture \cite[Section~8]{Craciun15}.
We do not claim new mathematics. Nor are the conclusions new in formal mathematics: \texttt{crnt-lean}
contains, in its own representation of networks, the deficiency zero theorem, existence of a global
forward solution from every positive state of a complex-balanced system, convergence of every global
forward solution from a positive state to the equilibrium of its class, and uniqueness of the positive
equilibrium in each class. Combining these gives the conclusions of Theorem~\ref{thm:main} for weakly
reversible deficiency-zero networks, although we did not find the combination stated as one theorem
(Section~\ref{sec:prior}). The Shah--Guo development proves the global attractor theorem for
complex-balanced systems in the representation of OpenAI and BitMiracle, by a different route. What this
paper adds is the bridge, and with it the deficiency-zero statement in that representation, whose
convergence part rests on the Shah--Guo proof rather than on that of \texttt{crnt-lean}.

\paragraph{Status of the upstream results.}
A machine-checked proof is as trustworthy as Lean's kernel and the faithfulness of the definitions in
its statement. The proofs of Theorem~\ref{thm:main} and Corollary~\ref{cor:stability} depend on the
upstream formalization of boundedness and persistence \cite{OpenAIPersistence}. Read literally, that
upstream theorem settles the boundedness and persistence conjectures for weakly reversible mass-action
systems. As far as we know it has not appeared in a refereed venue; Shah and Guo likewise report that
they checked its statement but did not review its proof beyond the kernel check
\cite[Section~5]{ShahGuo26}. OpenAI has since released a preprint proving the stronger permanence
conjecture for the same systems \cite{OpenAIPermanence}; we do not use it. We have checked that the
upstream statements we use say what we need, and we rely on the kernel for their proofs.

\paragraph{Proof strategy and organization.}
Section~\ref{sec:statement} fixes definitions and notation and states the main theorem precisely.
Section~\ref{sec:proof} proves it in four steps (Figure~\ref{fig:proof}). Step~1
(Section~\ref{sec:step-cb}) produces a positive complex-balanced state from weak reversibility and
deficiency zero; deficiency zero enters only here, through the equality of two row spaces. Step~2
(Section~\ref{sec:bridge}) carries the hypotheses and this state between the two libraries' notions of
network. Step~3 (Section~\ref{sec:step-persist}) uses complex balance to recover weak reversibility and
the persistence theorem to confine all trajectories from $x_0$ to a compact subset of the positive
orthant. Step~4 (Section~\ref{sec:step-hj}) is the Horn--Jackson argument: it identifies the positive
equilibria, proves uniqueness in each class, and shows that every cluster point of a trajectory is the
equilibrium. Section~\ref{sec:completion} assembles the proof, and Section~\ref{sec:stability} proves
stability. Section~\ref{sec:formal} records the formal statements, their correspondence with the paper,
and the verification. Section~\ref{sec:discussion} gives examples and discusses the hypotheses, prior
formalizations and limitations.

\section{Mass Action Systems, Deficiency and Complex Balance}\label{sec:statement}

\subsection{Networks}

We use the model of OpenAI's formalization, which the BitMiracle and Shah--Guo developments inherit
\cite{OpenAIPersistence,BitMiracle26,ShahGuo26}.

\begin{definition}\label{def:network}
A \emph{reaction network} $N$ on $d$ species is a finite set $E \subseteq \N^d \times \N^d$ of
\emph{reactions} $e = (y_e, y'_e)$, written $y_e \to y'_e$, with $y_e \neq y'_e$ for every $e \in E$.
\begin{enumerate}[label=(\alph*)]
\item The \emph{complexes} of $N$ are the sources and targets of its reactions,
  $\C = \{y_e : e \in E\} \cup \{y'_e : e \in E\}$, and $n = |\C|$.
\item The \emph{linkage classes} are the connected components of the undirected graph on $\C$ with an
  edge between $y_e$ and $y'_e$ for each $e \in E$; there are $\ell$ of them.
\item The \emph{stoichiometric subspace} is $S = \operatorname{span}_\R\{y'_e - y_e : e \in E\}
  \subseteq \R^d$, with $s = \dim S$.
\item The \emph{deficiency} is $\delta = n - \ell - s$.
\item $N$ is \emph{weakly reversible} if for every $e \in E$ there is a directed path of reactions of
  $N$ from $y'_e$ back to $y_e$.
\end{enumerate}
\end{definition}

The Lean structure for a network also carries a finite set of complexes that contains every source and
target. A listed complex that occurs in no reaction would add one complex and one linkage class and
leave $\delta$ unchanged; the Lean statement computes $\delta$ from the complexes that occur in
reactions, as in Definition~\ref{def:network}(a).

\subsection{Kinetics and complex balance}

\begin{definition}\label{def:kinetics}
Let $\kappa \in \R^{E}$ with $\kappa_e > 0$ for all $e$. The \emph{mass-action vector field} is
\[
  f_\kappa(x) = \sum_{e \in E} \kappa_e\, x^{y_e}\,(y'_e - y_e), \qquad x \in \R^d .
\]
The system is \emph{complex balanced at} $c \in \Rpos$ if for every $\eta \in \N^d$
\begin{equation}\label{eq:cb}
  \sum_{e :\, y'_e = \eta} \kappa_e\, c^{y_e} \;=\; \sum_{e :\, y_e = \eta} \kappa_e\, c^{y_e},
\end{equation}
that is, at $c$ the total flux into each complex equals the total flux out of it. For
$\eta \notin \C$ both sides are empty sums.
\end{definition}

\subsection{Solutions}

\begin{definition}\label{def:solution}
Let $x_0 \in \R^d$. A \emph{global forward solution} starting at $x_0$ is a map $x : \R \to \R^d$ with
$x(0) = x_0$ such that, for every $t \ge 0$, $x$ is differentiable at $t$ with derivative
$f_\kappa(x(t))$.
\end{definition}

This is the convention of the Shah--Guo and BitMiracle developments \cite{ShahGuo26,BitMiracle26}.
The derivative at $t = 0$ is two-sided, so $x$ is also defined to the left of $0$; since $f_\kappa$ is
polynomial, any classical forward solution extends a short time backwards, so this does not restrict
the result.

\begin{remark}[Parallel and trivial reactions]\label{rem:parallel}
Some authors, and \texttt{crnt-lean}, also allow several reactions with the same source and target, and
\emph{trivial} reactions $y \to y$. Such a network has the same vector field, stoichiometric subspace
and complex-balance equations as the network of Definition~\ref{def:network} obtained by merging
parallel reactions (adding their rate constants) and deleting trivial ones. Merging changes none of the
quantities in Definition~\ref{def:network}. Deleting a trivial reaction $y \to y$ either leaves $\C$ and
the linkage classes unchanged or removes a complex that forms a linkage class by itself, so $\delta$ and
weak reversibility are unchanged. Theorem~\ref{thm:main} therefore holds for such networks too. This
reduction is not part of the Lean development.
\end{remark}

\subsection{Matrices and notation}\label{sec:matrices}

Section~\ref{sec:step-cb} works with a finite family of reactions $(y_r \to y'_r)_{r \in \mathcal{R}}$:
$\mathcal{R}$ is a finite index set, and each $r \in \mathcal{R}$ has a \emph{source} $y_r \in \N^d$ and a
\emph{target} $y'_r \in \N^d$. Distinct indices may carry the same pair (parallel reactions), and
$y_r = y'_r$ is allowed (trivial reactions), as in \texttt{crnt-lean}. A network of
Definition~\ref{def:network} is the case $\mathcal{R} = E$. The complexes $\C$, the numbers $n$, $\ell$ and
$s$, the subspace $S$ and the deficiency $\delta = n - \ell - s$ are given by
Definition~\ref{def:network}(a)--(d) with $E$ replaced by $\mathcal{R}$. The family is \emph{weakly
reversible} if for every $r$ there is a directed path of reactions of the family, possibly of length zero,
from $y'_r$ to $y_r$; for a network of Definition~\ref{def:network} this is
Definition~\ref{def:network}(e), because $y_e \neq y'_e$. For $\kappa \in \R^{\mathcal{R}}$ with all
$\kappa_r > 0$, the family is \emph{complex balanced} at $c$ if \eqref{eq:cb} holds for every
$\eta \in \C$, with the sums taken over $r \in \mathcal{R}$.

For a finite set $I$, $\R^I$ denotes the real vectors indexed by $I$, with unit vectors $e_i$, and
$\R^{I \times J}$ the real matrices with rows indexed by $I$ and columns by $J$. We write $[P]$ for $1$ if
the statement $P$ holds and $0$ otherwise, $\langle u, v \rangle = \sum_i u_i v_i$ on $\R^d$, and $M^\top$
for the transpose of $M$. The \emph{row space} of $M$ is the range of $M^\top$; its dimension is
$\operatorname{rank} M^\top = \operatorname{rank} M$.
\begin{itemize}[leftmargin=1.5em]
\item The \emph{complex matrix} $Y \in \R^{d \times \C}$ has entries $Y_{i\eta} = \eta_i$: its column
  $\eta$ is the complex $\eta$.
\item The \emph{incidence matrix} $\partial \in \R^{\C \times \mathcal{R}}$ has entries
  $\partial_{\eta r} = [y'_r = \eta] - [y_r = \eta]$: its column $r$ is $e_{y'_r} - e_{y_r}$, which is
  zero for a trivial reaction.
\item The \emph{stoichiometric matrix} is $\Gamma = Y \partial \in \R^{d \times \mathcal{R}}$: its
  column $r$ is $y'_r - y_r$.
\item The \emph{kinetic matrix} $A_\kappa \in \R^{\C \times \C}$ acts by
  \[
    (A_\kappa v)_\eta = \sum_{r \in \mathcal{R}} \kappa_r\, v_{y_r} \bigl([y'_r = \eta] - [y_r = \eta]\bigr),
    \qquad v \in \R^{\C},\ \eta \in \C,
  \]
  and has entries $a_{\eta\zeta} = (A_\kappa e_\zeta)_\eta$. Up to sign and transposition it is the
  Laplacian of the reaction graph on $\C$ with edge weights $\kappa$.
\item The \emph{monomial vector} of $x \in \R^d$ is $\Psi(x) = (x^\eta)_{\eta \in \C} \in \R^{\C}$.
\item The functions $\exp$ and $\log$ act componentwise: $\exp p = (e^{p_1}, \dots, e^{p_d})$ for
  $p \in \R^d$, and $\log$ is applied to vectors with positive entries in $\R^d$ or $\R^{\C}$. For
  $\eta \in \N^d$ we have $(\exp p)^\eta = e^{\langle \eta, p \rangle}$.
\end{itemize}

\subsection{The main theorem}

\begin{theorem}[Theorem~\ref{thm:main}, precise form]\label{thm:main-precise}
Let $N$ be a reaction network on $d$ species that is weakly reversible and has deficiency zero, and let
$\kappa_e > 0$ for all $e \in E$. For every $x_0 \in \Rpos$ there is $\bar x \in \R^d$ such that
\begin{enumerate}[label=(\alph*)]
\item $\bar x \in \Rpos$, $f_\kappa(\bar x) = 0$ and $\bar x - x_0 \in S$;
\item every $z \in \Rpos$ with $f_\kappa(z) = 0$ and $z - x_0 \in S$ equals $\bar x$;
\item there is a global forward solution starting at $x_0$;
\item every global forward solution $x$ starting at $x_0$ satisfies $x(t) \to \bar x$ as $t \to \infty$.
\end{enumerate}
\end{theorem}

\begin{remark}\label{rem:statement}
(1) Uniqueness in (b) is among all positive equilibria in the class, not only the complex-balanced
ones. (2) Existence of a solution is a separate conclusion (c), so (d) cannot hold vacuously.
(3) The conclusion (d) quantifies over all global forward solutions, so it does not rely on uniqueness
of solutions. (4) The conclusions are those of the Shah--Guo theorem (Theorem~\ref{thm:shahguo}); only
the hypotheses differ, from ``complex balanced at some positive state'' to ``weakly reversible and of
deficiency zero''. (5) Stability of $\bar x$ is stated separately, in Corollary~\ref{cor:stability}.
\end{remark}

The Lean statement is reproduced in Section~\ref{sec:formal-statement}.

\section{Proof of the Main Theorem}\label{sec:proof}

\begin{figure}[ht]
\centering
\begin{tikzpicture}[
  box/.style={draw, rounded corners=2pt, align=flush center, text width=0.56\linewidth, inner sep=4pt,
    font=\small},
  sbox/.style={draw, rounded corners=2pt, align=flush center, text width=0.40\linewidth,
    inner sep=4pt, font=\small},
  arr/.style={-{Stealth[length=2mm]}, thick},
  lab/.style={right, font=\footnotesize, xshift=1mm},
  node distance=8mm]
\node[box] (h) {$N$ weakly reversible, $\delta = 0$, $\kappa_e > 0$ for all $e \in E$
  (Definition~\ref{def:network})};
\node[box, below=of h] (a) {$\iota N$ weakly reversible with deficiency zero, in the sense of
  \texttt{crnt-lean}};
\node[box, below=of a] (b) {$\iota N$ complex balanced at some $c \in \Rpos$, in the sense of
  \texttt{crnt-lean}};
\node[box, below=of b] (c) {$N$ complex balanced at $c$ (Definition~\ref{def:kinetics})};
\node[sbox, below=13mm of c, xshift=-0.23\linewidth] (d) {Theorem~\ref{thm:main-precise}: one
  positive equilibrium $\bar x$ in each class, global existence, convergence to $\bar x$};
\node[sbox, below=13mm of c, xshift=0.23\linewidth] (e) {Corollary~\ref{cor:stability}: every positive
  equilibrium is asymptotically stable relative to its class};
\draw[arr] (h) -- node[lab] {Step 2: Lemma~\ref{lem:bridge}(a), (b)} (a);
\draw[arr] (a) -- node[lab] {Step 1: Theorem~\ref{thm:dz-cb} (\texttt{crnt-lean})} (b);
\draw[arr] (b) -- node[lab] {Step 2: Lemma~\ref{lem:bridge}(d)} (c);
\draw[arr] (c.south) -- node[above left, font=\footnotesize] {Steps 3--4: Theorem~\ref{thm:shahguo}} (d.north);
\draw[arr] (c.south) -- node[above right, font=\footnotesize] {Proposition~\ref{prop:cb-stability}} (e.north);
\end{tikzpicture}
\caption{Structure of the proof. Each arrow is labelled with the result that justifies it;
Table~\ref{tab:corr} gives the Lean declarations for each result. The translation $\iota$ is
Definition~\ref{def:translation}. Proposition~\ref{prop:cb-stability} uses the complex-balanced state $c$
and Theorem~\ref{thm:shahguo}.}
\label{fig:proof}
\end{figure}
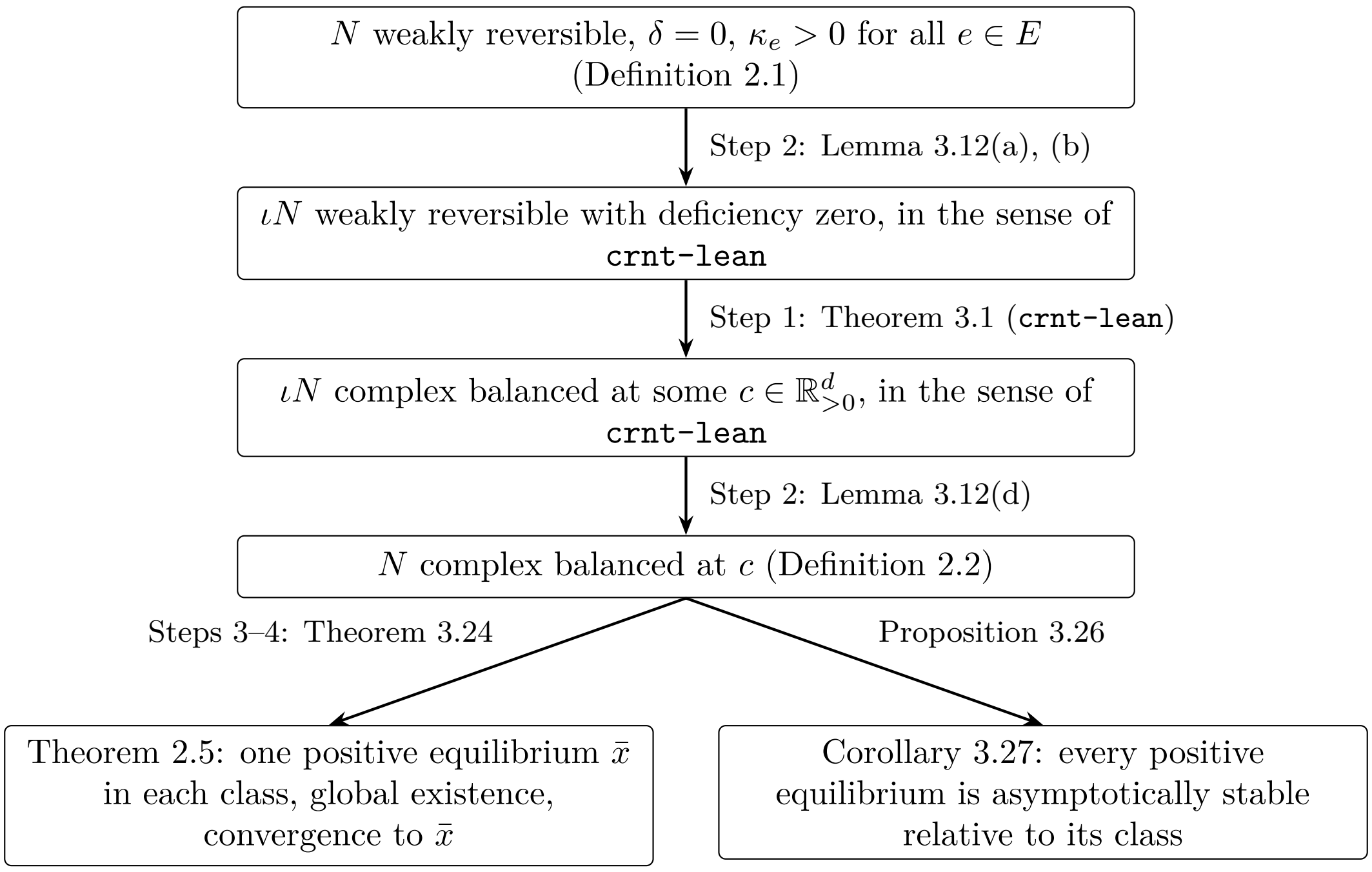

We prove Theorem~\ref{thm:main-precise} in four steps, shown in Figure~\ref{fig:proof}. Steps~1 and~2
produce a positive state at which $N$ is complex balanced; this is where weak reversibility and
deficiency zero are used, and no dynamics is involved. Steps~3 and~4 prove the global attractor theorem
for complex-balanced systems (Theorem~\ref{thm:shahguo}); they use neither deficiency zero nor weak
reversibility as a hypothesis. Step~1 is formalized in \texttt{crnt-lean}, which has its own notion of a
reaction network, and Steps~3 and~4 in the Shah--Guo development, which uses
Definition~\ref{def:network}; Step~2 translates between the two.

\subsection{Step 1: deficiency zero gives a complex-balanced state}\label{sec:step-cb}

The existence of a complex-balanced state for weakly reversible networks of deficiency zero is due to
Horn \cite{Horn72} and Feinberg \cite{Feinberg72}, building on Horn and Jackson \cite{HJ72}; see also
\cite{Feinberg87}. The proof below follows the formal proof in \texttt{crnt-lean} \cite{CRNTLean}, and
Section~\ref{sec:formal} lists the Lean declarations behind each numbered statement. Since
\texttt{crnt-lean} allows parallel and trivial reactions, we state the theorem for the reaction families
of Section~\ref{sec:matrices}; a network of Definition~\ref{def:network} is the case $\mathcal{R} = E$.

\begin{theorem}[Horn \cite{Horn72}, Feinberg \cite{Feinberg72}]\label{thm:dz-cb}
Let $(y_r \to y'_r)_{r \in \mathcal{R}}$ be a finite family of reactions that is weakly reversible and has
deficiency zero, and let $\kappa \in \R^{\mathcal{R}}$ with $\kappa_r > 0$ for every $r$. Then there is
$c \in \Rpos$ at which the family is complex balanced:
\[
  \sum_{r :\, y'_r = \eta} \kappa_r\, c^{y_r} \;=\; \sum_{r :\, y_r = \eta} \kappa_r\, c^{y_r}
  \qquad \text{for every } \eta \in \C .
\]
\end{theorem}

The proof has two halves. Weak reversibility gives a vector $b$ with positive entries in the kernel of
$A_\kappa$ (Lemmas~\ref{lem:dz-kinetic}--\ref{lem:dz-positive-kernel}). Deficiency zero makes the row
spaces of $\Gamma$ and $\partial$ equal (Lemmas~\ref{lem:dz-incidence} and~\ref{lem:dz-rows}), and this
lets us write a rescaling of $b$, constant on each linkage class, as $\Psi(c)$ (proof of
Theorem~\ref{thm:dz-cb}); Lemma~\ref{lem:dz-scaling} keeps the rescaled vector in the kernel. Lemma~\ref{lem:dz-cb-kernel}
turns $A_\kappa \Psi(c) = 0$ into complex balance. Throughout, the family and $\kappa$ are fixed, and
$a_{\eta\zeta}$ denote the entries of $A_\kappa$.

\begin{lemma}\label{lem:dz-cb-kernel}
For $x \in \R^d$ and $\eta \in \C$,
\[
  (A_\kappa \Psi(x))_\eta = \sum_{r :\, y'_r = \eta} \kappa_r\, x^{y_r} - \sum_{r :\, y_r = \eta} \kappa_r\, x^{y_r}.
\]
Hence $x$ satisfies the complex-balance equations at every $\eta \in \C$ if and only if
$A_\kappa \Psi(x) = 0$.
\end{lemma}

\begin{proof}
By the definitions of $A_\kappa$ and $\Psi$,
$(A_\kappa \Psi(x))_\eta = \sum_r \kappa_r x^{y_r} [y'_r = \eta] - \sum_r \kappa_r x^{y_r} [y_r = \eta]$,
and these two sums are the two sums in the formula. The vector $A_\kappa \Psi(x)$ is zero exactly when
each of its entries is zero, which gives the second claim.
\end{proof}

\begin{lemma}\label{lem:dz-kinetic}
\begin{enumerate}[label=(\alph*)]
\item $\sum_{\eta \in \C} (A_\kappa v)_\eta = 0$ for every $v \in \R^{\C}$. In particular
  $\sum_{\eta \in \C} a_{\eta\zeta} = 0$ for every $\zeta \in \C$.
\item $a_{\eta\zeta} \ge 0$ for $\eta \neq \zeta$, and $a_{\eta\eta} \ge -\sum_{r \in \mathcal{R}} \kappa_r$.
\item If $\eta$ and $\zeta$ lie in different linkage classes, then $a_{\eta\zeta} = 0$.
\end{enumerate}
\end{lemma}

\begin{proof}
(a) Interchanging the sums,
$\sum_\eta (A_\kappa v)_\eta = \sum_r \kappa_r v_{y_r} \sum_{\eta \in \C} ([y'_r = \eta] - [y_r = \eta])$.
Each inner sum is $1 - 1 = 0$, because $y_r$ and $y'_r$ belong to $\C$. For $v = e_\zeta$ the left side
is $\sum_\eta a_{\eta\zeta}$.

(b) By definition,
\[
  a_{\eta\zeta} = (A_\kappa e_\zeta)_\eta = \sum_r \kappa_r [y_r = \zeta] \bigl([y'_r = \eta] - [\zeta = \eta]\bigr).
\]
For $\eta \neq \zeta$ this equals $\sum_{r :\, y_r = \zeta,\ y'_r = \eta} \kappa_r \ge 0$. For
$\eta = \zeta$ the term of $r$ is $\kappa_r [y_r = \eta]([y'_r = \eta] - 1)$, which is $0$ or $-\kappa_r$
and hence at least $-\kappa_r$; summing over $r$ gives the bound.

(c) Then $\eta \neq \zeta$, and no reaction has source $\zeta$ and target $\eta$, since its edge would join
$\zeta$ and $\eta$ in the undirected graph that defines the linkage classes. The sum for $a_{\eta\zeta}$
in (b) is therefore empty.
\end{proof}

The next lemma is the part of Perron--Frobenius theory that the proof uses. As in \texttt{crnt-lean}, part
(a) is proved by Ces\`aro averages, without a topological fixed-point theorem.

\begin{lemma}\label{lem:dz-stochastic}
Let $I$ be a finite set with $m \ge 1$ elements, and let $P \in \R^{I \times I}$ have nonnegative entries
and column sums $\sum_{i \in I} P_{ij} = 1$ for every $j$.
\begin{enumerate}[label=(\alph*)]
\item There is $b \in \R^I$ with $b_i \ge 0$ for all $i$ and $Pb = b$ such that
  $\sum_{i \in T} b_i = |T|/m$ for every $T \subseteq I$ with
  $\sum_{i \in T} (Pv)_i = \sum_{i \in T} v_i$ for all $v \in \R^I$.
\item Let $b \in \R^I$ have nonnegative entries and satisfy $Pb = b$. If $i = i_0, i_1, \dots, i_k = j$ are
  indices with $P_{i_{t-1} i_t} \neq 0$ for $1 \le t \le k$, and $b_j > 0$, then $b_i > 0$.
\end{enumerate}
\end{lemma}

\begin{proof}
(a) Let $\Delta = \{x \in \R^I : x_i \ge 0 \text{ for all } i,\ \sum_i x_i = 1\}$, a compact convex set.
$P$ maps $\Delta$ into itself: $(Px)_i = \sum_j P_{ij} x_j \ge 0$ and
$\sum_i (Px)_i = \sum_j (\sum_i P_{ij}) x_j = \sum_j x_j = 1$. Put $u^{(0)} = (1/m, \dots, 1/m) \in \Delta$,
$u^{(k+1)} = P u^{(k)}$ and $w^{(q)} = (q+1)^{-1} \sum_{k=0}^{q} u^{(k)}$. Then every $u^{(k)}$ lies in
$\Delta$, so does every $w^{(q)}$ by convexity, and the sum telescopes:
$P w^{(q)} - w^{(q)} = (q+1)^{-1} (u^{(q+1)} - u^{(0)})$. Entries of points of $\Delta$ lie in $[0,1]$, so
every entry of $P w^{(q)} - w^{(q)}$ has absolute value at most $(q+1)^{-1}$. By compactness a subsequence
$w^{(q_j)}$ converges to some $b \in \Delta$, and since $P$ is continuous,
$Pb - b = \lim_j (P w^{(q_j)} - w^{(q_j)}) = 0$, and $b_i \ge 0$ because $b \in \Delta$. Now let $T$ be
as in the statement.
Applying its property to $v = u^{(k)}$ gives $\sum_{i \in T} u^{(k+1)}_i = \sum_{i \in T} u^{(k)}_i$, so
$\sum_{i \in T} u^{(k)}_i = \sum_{i \in T} u^{(0)}_i = |T|/m$ for all $k$. Averaging,
$\sum_{i \in T} w^{(q)}_i = |T|/m$ for all $q$, and passing to the limit along $q_j$ gives
$\sum_{i \in T} b_i = |T|/m$.

(b) Induction on $k$. For $k = 0$ we have $i = j$. For $k \ge 1$ the induction hypothesis, applied to the
indices $i_1, \dots, i_k$, gives $b_{i_1} > 0$. Every term of $b_i = (Pb)_i = \sum_l P_{il} b_l$ is
nonnegative, and $P_{i i_1} > 0$ because it is nonnegative and nonzero, so
$b_i \ge P_{i i_1} b_{i_1} > 0$.
\end{proof}

\begin{lemma}\label{lem:dz-wr-linked}
If the family is weakly reversible and $\eta, \zeta \in \C$ lie in the same linkage class, then there is a
directed path of reactions, possibly of length zero, from $\eta$ to $\zeta$.
\end{lemma}

\begin{proof}
There are complexes $\eta = \eta_0, \eta_1, \dots, \eta_k = \zeta$ such that for each $t$ some reaction
$r_t$ goes from $\eta_{t-1}$ to $\eta_t$ or from $\eta_t$ to $\eta_{t-1}$. We induct on $k$; for $k = 0$
take the empty path. For $k \ge 1$, the induction hypothesis gives a path from $\eta$ to $\eta_{k-1}$. If
$r_k$ goes from $\eta_{k-1}$ to $\eta_k$, append $r_k$. Otherwise $y'_{r_k} = \eta_{k-1}$ and
$y_{r_k} = \eta_k$, and weak reversibility gives a path from $\eta_{k-1}$ to $\eta_k$; append it.
\end{proof}

\begin{lemma}\label{lem:dz-positive-kernel}
If the family is weakly reversible, there is $b \in \R^{\C}$ with $b_\eta > 0$ for every $\eta \in \C$ and
$A_\kappa b = 0$.
\end{lemma}

\begin{proof}
If $\C$ is empty, the empty vector works. Otherwise $n \ge 1$. Put $\lambda = 1 + \sum_r \kappa_r$ and
let $P \in \R^{\C \times \C}$ have entries $P_{\eta\zeta} = [\eta = \zeta] + \lambda^{-1} a_{\eta\zeta}$. By
Lemma~\ref{lem:dz-kinetic}(b), $P_{\eta\zeta} \ge 0$ for $\eta \neq \zeta$ and
$P_{\eta\eta} \ge 1 - \lambda^{-1} \sum_r \kappa_r > 0$. By Lemma~\ref{lem:dz-kinetic}(a), every column
of $P$ sums to $1$. Since $Pv = v + \lambda^{-1} A_\kappa v$, we have $Pv = v$ if and only if
$A_\kappa v = 0$.

Let $T \subseteq \C$ be a linkage class and $v \in \R^{\C}$. Then
$\sum_{\eta \in T} (A_\kappa v)_\eta = \sum_{\zeta \in \C} v_\zeta \sum_{\eta \in T} a_{\eta\zeta}$. For
$\zeta \in T$ the inner sum is the whole column sum $\sum_{\eta \in \C} a_{\eta\zeta} = 0$, because
$a_{\eta\zeta} = 0$ for $\eta \notin T$ (Lemma~\ref{lem:dz-kinetic}(a),(c)); for $\zeta \notin T$ each
term is zero by Lemma~\ref{lem:dz-kinetic}(c). Hence $\sum_{\eta \in T} (Pv)_\eta = \sum_{\eta \in T} v_\eta$.
Lemma~\ref{lem:dz-stochastic}(a), with $I = \C$ and $m = n$, now gives $b \in \R^{\C}$ with nonnegative
entries, $Pb = b$, and hence
$A_\kappa b = 0$, such that $\sum_{\eta \in T} b_\eta = |T|/n > 0$ for every linkage class $T$.

Fix $\eta \in \C$, let $T$ be its linkage class, and choose $\zeta \in T$ with $b_\zeta > 0$. By
Lemma~\ref{lem:dz-wr-linked} there are complexes $\zeta = \zeta_0, \zeta_1, \dots, \zeta_k = \eta$ and
reactions $r_1, \dots, r_k$ with $r_t$ going from $\zeta_{t-1}$ to $\zeta_t$. Each
$P_{\zeta_t \zeta_{t-1}}$ is nonzero: if $\zeta_t = \zeta_{t-1}$ it is a diagonal entry, and otherwise
the formula in the proof of Lemma~\ref{lem:dz-kinetic}(b) gives
$P_{\zeta_t \zeta_{t-1}} = \lambda^{-1} a_{\zeta_t \zeta_{t-1}} \ge \lambda^{-1} \kappa_{r_t} > 0$.
Lemma~\ref{lem:dz-stochastic}(b), applied to the indices $\eta = \zeta_k, \zeta_{k-1}, \dots, \zeta_0 = \zeta$,
gives $b_\eta > 0$.
\end{proof}

\begin{lemma}\label{lem:dz-incidence}
\begin{enumerate}[label=(\alph*)]
\item For $w \in \R^{\C}$ and $r \in \mathcal{R}$, $(\partial^\top w)_r = w_{y'_r} - w_{y_r}$. Hence
  $\partial^\top w = 0$ if and only if $w$ is constant on every linkage class.
\item $\operatorname{rank} \partial = n - \ell$.
\end{enumerate}
\end{lemma}

\begin{proof}
(a) $(\partial^\top w)_r = \sum_\eta ([y'_r = \eta] - [y_r = \eta]) w_\eta = w_{y'_r} - w_{y_r}$. If $w$ is
constant on every linkage class, this vanishes, since $y_r$ and $y'_r$ are joined by an edge. Conversely,
if $w_{y'_r} = w_{y_r}$ for every $r$, then $w$ takes equal values at the two ends of every edge of the
undirected graph defining the linkage classes, hence at the two ends of every path in it, hence on every
linkage class.

(b) Let $L$ be the set of linkage classes, so $|L| = \ell$, and let $\pi : \C \to L$ send a complex to its
class. The linear map $\R^L \to \R^{\C}$, $f \mapsto f \circ \pi$, is injective because $\pi$ is surjective,
and by (a) its image is $\ker \partial^\top$. Hence $\dim \ker \partial^\top = \ell$. The rank--nullity
theorem for $\partial^\top : \R^{\C} \to \R^{\mathcal{R}}$ gives $\operatorname{rank} \partial^\top + \ell = n$,
and $\operatorname{rank} \partial^\top = \operatorname{rank} \partial$.
\end{proof}

\begin{lemma}\label{lem:dz-rows}
\begin{enumerate}[label=(\alph*)]
\item For $p \in \R^d$, $(Y^\top p)_\eta = \langle \eta, p \rangle$ for $\eta \in \C$, and
  $(\Gamma^\top p)_r = (Y^\top p)_{y'_r} - (Y^\top p)_{y_r} = \langle y'_r - y_r, p \rangle$ for
  $r \in \mathcal{R}$.
\item The row space of $\Gamma$ is contained in the row space of $\partial$. They have dimensions $s$ and
  $n - \ell$.
\item If $\delta = 0$, the row spaces of $\Gamma$ and $\partial$ are equal.
\end{enumerate}
\end{lemma}

\begin{proof}
(a) The first formula is $(Y^\top p)_\eta = \sum_i \eta_i p_i$. Since $\Gamma^\top = \partial^\top Y^\top$,
Lemma~\ref{lem:dz-incidence}(a) with $w = Y^\top p$ gives the second, and the first formula gives the
third expression.

(b) The range of $\Gamma^\top = \partial^\top Y^\top$ is $\partial^\top$ applied to the range of
$Y^\top$, which lies in the range of $\partial^\top$. The columns of $\Gamma$ are the vectors
$Y(e_{y'_r} - e_{y_r}) = y'_r - y_r$, so the column space of $\Gamma$ is $S$ and the row space of $\Gamma$
has dimension $\operatorname{rank} \Gamma = s$. The row space of $\partial$ has dimension
$\operatorname{rank} \partial = n - \ell$ by Lemma~\ref{lem:dz-incidence}(b).

(c) If $\delta = 0$ then $s = n - \ell$. By (b) the row space of $\Gamma$ is a subspace of the row space of
$\partial$ of the same finite dimension, so the two are equal.
\end{proof}

\begin{remark}\label{rem:dz-defect}
The restriction of $Y$ to the column space $\operatorname{im} \partial$ of $\partial$ has image
$\operatorname{im}(Y\partial) = \operatorname{im} \Gamma = S$ and kernel $\ker Y \cap \operatorname{im} \partial$,
so the rank--nullity theorem gives
$\operatorname{rank} \partial = s + \dim(\ker Y \cap \operatorname{im} \partial)$. With
Lemma~\ref{lem:dz-incidence}(b) this becomes $\delta = \dim(\ker Y \cap \operatorname{im} \partial)$. In
particular $\delta \ge 0$, and $\delta = 0$ if and only if $\ker Y \cap \operatorname{im} \partial = \{0\}$.
\texttt{crnt-lean} proves Lemma~\ref{lem:dz-rows}(c) through this identity: $\delta = 0$ gives
$\ker Y \cap \operatorname{im} \partial = \{0\}$, hence $\operatorname{rank} \partial = s$.
\end{remark}

\begin{lemma}\label{lem:dz-scaling}
Let $b \in \R^{\C}$ satisfy $A_\kappa b = 0$, and let $\psi \in \R^{\C}$ satisfy $\psi_{y'_r} = \psi_{y_r}$
for every $r \in \mathcal{R}$. Then the vector $(b_\eta e^{\psi_\eta})_{\eta \in \C}$ lies in
$\ker A_\kappa$.
\end{lemma}

\begin{proof}
Write $\tilde b_\eta = b_\eta e^{\psi_\eta}$ and fix $\eta \in \C$. The term of $r$ in
$(A_\kappa \tilde b)_\eta$ is $\kappa_r b_{y_r} e^{\psi_{y_r}} ([y'_r = \eta] - [y_r = \eta])$. If the
bracket is nonzero, then $y_r = \eta$ or $y'_r = \eta$, and in both cases $\psi_{y_r} = \psi_\eta$, using
the hypothesis in the second case. So every term equals $e^{\psi_\eta}$ times the term of $r$ in
$(A_\kappa b)_\eta$, and $(A_\kappa \tilde b)_\eta = e^{\psi_\eta} (A_\kappa b)_\eta = 0$.
\end{proof}

\begin{proof}[Proof of Theorem~\ref{thm:dz-cb}]
Lemma~\ref{lem:dz-positive-kernel} gives $b \in \R^{\C}$ with positive entries and $A_\kappa b = 0$.
Define $\beta \in \R^{\mathcal{R}}$ by $\beta_r = \log b_{y'_r} - \log b_{y_r}$. By
Lemma~\ref{lem:dz-incidence}(a), $\beta = \partial^\top (\log b)$, so $\beta$ lies in the row space of
$\partial$, which by Lemma~\ref{lem:dz-rows}(c) is the row space of $\Gamma$. Hence there is $p \in \R^d$
with $\Gamma^\top p = \beta$, that is, by Lemma~\ref{lem:dz-rows}(a),
\[
  \langle y'_r, p \rangle - \langle y_r, p \rangle = \log b_{y'_r} - \log b_{y_r}
  \qquad \text{for every } r \in \mathcal{R}.
\]
Define $\psi \in \R^{\C}$ by $\psi_\eta = \langle \eta, p \rangle - \log b_\eta$. The displayed equation
says $\psi_{y'_r} = \psi_{y_r}$ for every $r$. Put $c = \exp p \in \Rpos$. For $\eta \in \C$,
$c^\eta = e^{\langle \eta, p \rangle} = b_\eta e^{\psi_\eta}$, so $\Psi(c) = (b_\eta e^{\psi_\eta})_{\eta \in \C}$
and Lemma~\ref{lem:dz-scaling} gives $A_\kappa \Psi(c) = 0$. By Lemma~\ref{lem:dz-cb-kernel}, the family
is complex balanced at $c$.
\end{proof}

Weak reversibility enters only through Lemma~\ref{lem:dz-positive-kernel}, and deficiency zero only
through Lemma~\ref{lem:dz-rows}(c).

\subsection{Step 2: translating the network to \texttt{crnt-lean} and complex balance back}\label{sec:bridge}

Theorem~\ref{thm:dz-cb} is a statement about \texttt{crnt-lean} networks, and
Theorem~\ref{thm:shahguo} below is a statement about networks in the sense of
Definition~\ref{def:network}. This step translates a network of Definition~\ref{def:network} into
\texttt{crnt-lean} and carries a positive complex-balanced state back.

\begin{definition}[Translation]\label{def:translation}
For a reaction network $N$ with reaction set $E$, let $\iota N$ be the \texttt{crnt-lean} network on the
species $\{1, \dots, d\}$ whose index set of reactions is $E$ itself, the reaction with index $e$ going
from $y_e$ to $y'_e$. Positive rate constants $\kappa$ of $N$ are used unchanged as rate constants of
$\iota N$.
\end{definition}

So $N$ and $\iota N$ have literally the same reactions; what differs is the surrounding definitions.

\begin{lemma}[Bridge]\label{lem:bridge}
Let $N$ be a reaction network and $\kappa$ positive rate constants.
\begin{enumerate}[label=(\alph*)]
\item $\iota N$ is weakly reversible in the sense of \texttt{crnt-lean} if and only if $N$ is weakly
  reversible in the sense of Definition~\ref{def:network}(e).
\item The complexes of $\iota N$ are the complexes $\C$ of $N$, its linkage classes are those of $N$, and
  its stoichiometric subspace is $S$. In particular $\iota N$ has deficiency $\delta$.
\item The mass-action vector field of $\iota N$ is $f_\kappa$.
\item If $\iota N$ is complex balanced at $c \in \Rpos$ in the sense of \texttt{crnt-lean}, then $N$ is
  complex balanced at $c$ in the sense of Definition~\ref{def:kinetics}.
\end{enumerate}
\end{lemma}

\begin{proof}
(a) A one-step reaction from $y$ to $z$ exists in $\iota N$ exactly when $(y, z) \in E$, so the two
reaction graphs are the same. A path in $N$ is a path in $\iota N$. Conversely, a path in $\iota N$ from
$y'_e$ to $y_e$ has positive length, since a path of length zero would force $y'_e = y_e$, which
Definition~\ref{def:network} excludes.

(b) Both complex sets are the sources and targets of $E$, the undirected edges are the same, and the
spanning vectors $y'_e - y_e$ of the two stoichiometric subspaces are the same.

(c) The two vector fields are the same sum over $e \in E$, term by term.

(d) For $\eta \in \C$, the equation \eqref{eq:cb} at $\eta$ is the same sum over the same reactions in
both libraries. For $\eta \notin \C$, both sides of \eqref{eq:cb} for $N$ are empty sums.
\end{proof}

Part (c) is not used in the proof below. It confirms that the hypothesis of Step~1, applied to
$\iota N$, concerns the same dynamical system as the conclusion of Steps~3 and~4.
In Lean, $\iota$ is \lean{DZGAC.toCRNT} for networks and \lean{DZGAC.toRates} for rate constants, and
the main theorem takes its deficiency hypothesis in the form \lean{(toCRNT N).DeficiencyZero}, that is,
``$\iota N$ has deficiency zero''. By Lemma~\ref{lem:bridge}(b) this is $\delta = 0$ for $N$. The Lean
development proves the parts of (b) that concern the stoichiometric subspace and the complexes (every
complex of $\iota N$ is a listed complex of $N$); it does not need the part about linkage classes,
because \texttt{crnt-lean} computes $\ell$ directly on the reactions of $\iota N$, which are those of $N$.

\begin{corollary}\label{cor:cb-state}
Let $N$ be a reaction network that is weakly reversible and has deficiency zero, and let $\kappa_e > 0$
for all $e \in E$. Then $N$ is complex balanced at some $c \in \Rpos$.
\end{corollary}

\begin{proof}
By Lemma~\ref{lem:bridge}(a) and (b), $\iota N$ is weakly reversible and has deficiency zero. By
Theorem~\ref{thm:dz-cb}, applied to $\iota N$ with the rate constants $\kappa$, the network $\iota N$ is
complex balanced at some $c \in \Rpos$. By Lemma~\ref{lem:bridge}(d), $N$ is complex balanced at $c$.
\end{proof}

Corollary~\ref{cor:cb-state} is not a separate declaration in Lean: its two lines open the proofs of
both the main theorem and the stability corollary.

\subsection{Step 3: boundedness, persistence and a compact container}\label{sec:step-persist}

Throughout this subsection and the next, $N$ is a reaction network on $d$ species, $\kappa_e > 0$ for
all $e \in E$, and $\|\cdot\|$ is the maximum norm on $\R^d$. The next subsection uses persistence
only through Corollary~\ref{cor:container}.

\begin{lemma}[Regrouping by complexes]\label{lem:regroup}
Suppose the system is complex balanced at $c \in \Rpos$, and put $w_e = \kappa_e c^{y_e}$ for
$e \in E$. Then for every function $g \colon \N^d \to \R$,
\[
  \sum_{e \in E} w_e \bigl( g(y'_e) - g(y_e) \bigr) = 0 .
\]
\end{lemma}

\begin{proof}
Sources and targets of reactions lie in $\C$. Sorting the reactions by target, and separately by
source,
\[
  \sum_{e \in E} w_e\, g(y'_e) = \sum_{\eta \in \C} g(\eta) \sum_{e :\, y'_e = \eta} w_e,
  \qquad
  \sum_{e \in E} w_e\, g(y_e) = \sum_{\eta \in \C} g(\eta) \sum_{e :\, y_e = \eta} w_e .
\]
By \eqref{eq:cb} the inner sums on the two sides agree for every $\eta$, so the totals are equal.
\end{proof}

The next lemma is classical \cite{Horn72,Feinberg72}; the proof is the one formalized by Shah and Guo
\cite{ShahGuo26}.

\begin{lemma}[Complex balance implies weak reversibility]\label{lem:cb-wr}
If the system is complex balanced at some $c \in \Rpos$, then $N$ is weakly reversible.
\end{lemma}

\begin{proof}
Suppose not, and fix $e_0 \in E$ such that no directed path of reactions leads from $y'_{e_0}$ to
$y_{e_0}$. Let $R$ be the set of complexes reachable from $y'_{e_0}$ by a directed path of reactions,
the path of length zero included, and let $g$ be the indicator function of $R$. If $y_e \in R$ for some
$e \in E$, appending $e$ to a path shows $y'_e \in R$; hence $g(y'_e) \ge g(y_e)$ for every $e$. Since
$w_e = \kappa_e c^{y_e} > 0$, every term of the sum in Lemma~\ref{lem:regroup} is nonnegative, and as
the sum vanishes, so does every term. But $y'_{e_0} \in R$ and $y_{e_0} \notin R$: a path of length
zero would give $y_{e_0} = y'_{e_0}$, which Definition~\ref{def:network} excludes, and a path of
positive length is excluded by the choice of $e_0$. So the term of $e_0$ equals $w_{e_0} > 0$, a
contradiction.
\end{proof}

\begin{theorem}[OpenAI \cite{OpenAIPersistence}]\label{thm:persistence}
Let $d \ge 1$, let $N$ be weakly reversible, let $\kappa_e > 0$ for all $e \in E$, and let
$x_0 \in \Rpos$. Then there is $\varepsilon$ with $0 < \varepsilon < 1$ such that
\begin{enumerate}[label=(\alph*)]
\item there is a global forward solution starting at $x_0$, and
\item every global forward solution $x$ starting at $x_0$ satisfies
  $\varepsilon \le x_i(t) \le \varepsilon^{-1}$ for all $t \ge 0$ and $i = 1, \dots, d$.
\end{enumerate}
\end{theorem}

We do not prove Theorem~\ref{thm:persistence}. Its formal proof is OpenAI's \cite{OpenAIPersistence},
as adapted by BitMiracle \cite{BitMiracle26}, and we use it unchanged through the Shah--Guo
development; a complete written proof, of the equivalent bound $|\log x_i(t)| \le L$, is given in
\cite[Section~3.1]{BitMiracle26}. As noted in Section~\ref{sec:intro}, the theorem has been machine
checked but, to our knowledge, not refereed. One $\varepsilon$ serves every global forward solution
from $x_0$; it depends on $N$, $\kappa$ and $x_0$.

The proof traps trajectories with an affine barrier $F = \min_j \ell_j$, the minimum of finitely many
affine functions $\ell_j(x) = \langle r_j, x\rangle + b_j$, one of which is constant with value $F_0$ and
active at $x_0$. Then $F \le F_0$, and the plateau $P = \{F = F_0\}$ is a convex polyhedron containing
$x_0$. Two properties are arranged on a box $[h, h^{-1}]^d$ with $h$ small. First,
$\langle r_j, f_\kappa(z)\rangle \ge 0$ for every branch $j$ active at $z$, so $F$ does not decrease
along trajectories in the box. Second, $x_0$ lies in the interior of the box and the constant branch is
inactive on its boundary, so $P$ does not meet the boundary; since $P$ is convex and contains $x_0$, it
lies in the interior of the box and is compact, and trajectories starting in $P$ remain in $P$. The first property rests on cut-flux dominance: if
complexes of greater height $\langle r, y\rangle$ have much smaller monomials $z^y$, then across each
height level crossed by some downward reaction, weak reversibility supplies an upward reaction across
the same level whose flux exceeds the total flux of the downward reactions, and summing over levels
gives $\langle r, f_\kappa(z)\rangle \ge 0$. With
$z_i = h^{p_i}$ one has $z^y = h^{\langle p, y\rangle}$, and the main work is to fix the directions $r_j$
before $h$ so that every branch active at $h^p$ has direction close to $p$. In the formal proof, $P$ is
a compact, convex, forward invariant polyhedron in $\Rpos$ containing $x_0$, from which global
existence and $\varepsilon$ follow.

\begin{lemma}[Invariance of the compatibility class]\label{lem:class-invariance}
Let $x_0 \in \R^d$ and let $x$ be a global forward solution starting at $x_0$. Then
$x(t) - x_0 \in S$ for every $t \ge 0$.
\end{lemma}

\begin{proof}
By definition $f_\kappa(z)$ is a linear combination of reaction vectors, so $f_\kappa(z) \in S$ for all
$z \in \R^d$. Let $u \in S^\perp$ and $\varphi(t) = \langle u, x(t)\rangle$. At every $t \ge 0$,
$\varphi$ is differentiable with derivative $\langle u, f_\kappa(x(t))\rangle = 0$. For $t > 0$,
$\varphi$ is thus continuous on $[0,t]$ and has zero derivative on $(0,t)$, and the mean value theorem
gives $\varphi(t) = \varphi(0)$, that is, $\langle u, x(t) - x_0\rangle = 0$; for $t = 0$ this is
trivial. Hence $x(t) - x_0 \in (S^\perp)^\perp = S$.
\end{proof}

\begin{corollary}[A compact container]\label{cor:container}
Let $d \ge 1$, suppose the system is complex balanced at some $c \in \Rpos$, and let $x_0 \in \Rpos$.
There is $\varepsilon$ with $0 < \varepsilon < 1$ such that the set
\[
  K = [\varepsilon, \varepsilon^{-1}]^d \cap (x_0 + S)
\]
has the following properties.
\begin{enumerate}[label=(\alph*)]
\item $K$ is compact and $K \subseteq \Rpos$.
\item There is a global forward solution starting at $x_0$.
\item Every global forward solution $x$ starting at $x_0$ satisfies $x(t) \in K$ for all $t \ge 0$.
\item There is $B > 0$ such that $\|f_\kappa(z)\| \le B$ for all $z \in K$.
\end{enumerate}
\end{corollary}

\begin{proof}
By Lemma~\ref{lem:cb-wr}, $N$ is weakly reversible, so Theorem~\ref{thm:persistence} gives
$\varepsilon \in (0,1)$ together with (b). For $t \ge 0$, a global forward solution from $x_0$ lies in
the box $[\varepsilon, \varepsilon^{-1}]^d$ by Theorem~\ref{thm:persistence}(b) and in $x_0 + S$ by
Lemma~\ref{lem:class-invariance}, which is (c). The box is compact and $x_0 + S$ is closed, so $K$ is
compact, and every coordinate of a point of $K$ is at least $\varepsilon > 0$; this is (a). The map
$f_\kappa$ is polynomial, hence continuous, so $\|f_\kappa\|$ is bounded on $K$ by some $B_0 \ge 0$, and
$B = B_0 + 1$ gives (d).
\end{proof}

\subsection{Step 4: the Horn--Jackson argument for complex-balanced systems}\label{sec:step-hj}

Throughout this subsection the system is complex balanced at a fixed $c \in \Rpos$, and
$w_e = \kappa_e c^{y_e} > 0$ for $e \in E$. The argument is that of Horn and Jackson \cite{HJ72}. We
follow its formalization by Shah and Guo \cite{ShahGuo26}, which adapts the detailed-balanced proof of
BitMiracle \cite{BitMiracle26} and, like it, replaces LaSalle's invariance principle by a descent
argument \cite[Lemma~3.20]{BitMiracle26}. Nothing in this subsection is new.

Logarithms of vectors are taken componentwise. For $x \in \Rpos$ and $\eta \in \N^d$ put
\[
  L_\eta(x) = \langle \eta, \log x - \log c \rangle = \sum_{i=1}^d \eta_i (\log x_i - \log c_i).
\]
Since $x^\eta = \exp\langle \eta, \log x\rangle$ for $x \in \Rpos$, we have $x^\eta = c^\eta e^{L_\eta(x)}$.
The \emph{Horn--Jackson function} and its \emph{dissipation} relative to $c$ are
\[
  V(x) = \sum_{i=1}^d \bigl( x_i(\log x_i - \log c_i) - x_i + c_i \bigr), \qquad
  D(x) = \sum_{i=1}^d (\log x_i - \log c_i)\, f_{\kappa,i}(x) \qquad (x \in \Rpos),
\]
where $f_{\kappa,i}$ is the $i$-th component of $f_\kappa$. Thus $D(x)$ is the derivative of $V$ at $x$
in the direction $f_\kappa(x)$.

\begin{lemma}[Properties of $V$ and $D$]\label{lem:hj-props}
\begin{enumerate}[label=(\alph*)]
\item $V(x) \ge 0$ for every $x \in \Rpos$.
\item Let $x \colon \R \to \R^d$ be differentiable at $t$ with derivative $f_\kappa(x(t))$, and let
  $x(t) \in \Rpos$. Then $s \mapsto V(x(s))$, which is defined for $s$ near $t$, is differentiable at
  $t$ with derivative $D(x(t))$.
\item $D$ is continuous on $\Rpos$.
\end{enumerate}
\end{lemma}

\begin{proof}
(a) For $a, b > 0$, the inequality $\log(b/a) \le b/a - 1$ multiplied by $a$ gives
$a(\log a - \log b) - a + b \ge 0$. Take $a = x_i$, $b = c_i$ and sum over $i$.

(b) As $x$ is continuous at $t$ and $x(t) \in \Rpos$, we have $x(s) \in \Rpos$ for $s$ near $t$. Write
$\dot x_i = f_{\kappa,i}(x(t))$. By the chain rule the $i$-th summand of $V(x(s))$ has derivative
$\dot x_i (\log x_i(t) - \log c_i) + x_i(t) \cdot \dot x_i / x_i(t) - \dot x_i
= (\log x_i(t) - \log c_i)\, f_{\kappa,i}(x(t))$ at $s = t$. Sum over $i$.

(c) The logarithm is continuous on $(0, \infty)$ and $f_\kappa$ is polynomial.
\end{proof}

\begin{lemma}[Dissipation under complex balance]\label{lem:dissipation}
Let $x \in \Rpos$, and put $a_e = L_{y_e}(x)$ and $b_e = L_{y'_e}(x)$ for $e \in E$. Then
\[
  D(x) = \sum_{e \in E} w_e\, e^{a_e} (b_e - a_e) \;\le\; 0 ,
\]
and if $D(x) = 0$, then $a_e = b_e$ for every $e \in E$.
\end{lemma}

\begin{proof}
Exchanging the sums over $i$ and $e$ in the definition of $D$ gives
\[
  D(x) = \sum_{e \in E} \kappa_e x^{y_e} \sum_{i=1}^d (y'_{e,i} - y_{e,i})(\log x_i - \log c_i)
       = \sum_{e \in E} \kappa_e x^{y_e} (b_e - a_e),
\]
and $\kappa_e x^{y_e} = \kappa_e c^{y_e} e^{a_e} = w_e e^{a_e}$. This is the identity. For real numbers
$a$ and $b$,
\begin{equation}\label{eq:exp-ineq}
  e^{a}(b - a) \le e^{b} - e^{a}, \quad \text{with strict inequality if } a \ne b,
\end{equation}
because $1 + s \le e^s$, strictly for $s \ne 0$; take $s = b - a$ and multiply by $e^a > 0$. Applying
\eqref{eq:exp-ineq} to each term, with weight $w_e > 0$, and then Lemma~\ref{lem:regroup} with
$g(\eta) = e^{L_\eta(x)}$,
\[
  D(x) \le \sum_{e \in E} w_e \bigl( e^{b_e} - e^{a_e} \bigr) = 0 .
\]
For the equality case consider the slacks
$T_e = w_e \bigl( e^{b_e} - e^{a_e} - e^{a_e}(b_e - a_e) \bigr) \ge 0$. By the identity and
Lemma~\ref{lem:regroup}, $\sum_e T_e = -D(x)$. If $D(x) = 0$, every $T_e$ vanishes, and since $w_e > 0$
and \eqref{eq:exp-ineq} is strict when $a_e \ne b_e$, this forces $a_e = b_e$ for every $e$.
\end{proof}

\begin{lemma}[Zero dissipation and equilibria]\label{lem:zero-dissip}
For $x \in \Rpos$ the following are equivalent:
\begin{enumerate}[label=(\roman*)]
\item $f_\kappa(x) = 0$;
\item $D(x) = 0$;
\item $\langle \log x - \log c,\; y'_e - y_e \rangle = 0$ for every $e \in E$.
\end{enumerate}
\end{lemma}

\begin{proof}
(i)$\Rightarrow$(ii) is immediate from the definition of $D$. (ii)$\Rightarrow$(iii) is the last
assertion of Lemma~\ref{lem:dissipation}, since
$\langle \log x - \log c, y'_e - y_e\rangle = L_{y'_e}(x) - L_{y_e}(x) = b_e - a_e$ in its notation.
(iii)$\Rightarrow$(i): fix a coordinate $i$. Using $\kappa_e x^{y_e} = w_e e^{a_e}$ and $a_e = b_e$,
\[
  f_{\kappa,i}(x) = \sum_{e \in E} w_e e^{a_e} (y'_{e,i} - y_{e,i})
  = \sum_{e \in E} w_e \bigl( e^{b_e} y'_{e,i} - e^{a_e} y_{e,i} \bigr)
  = \sum_{e \in E} w_e \bigl( g(y'_e) - g(y_e) \bigr)
\]
with $g(\eta) = e^{L_\eta(x)} \eta_i$, and this vanishes by Lemma~\ref{lem:regroup}.
\end{proof}

No decomposition into linkage classes is needed: in Lemmas~\ref{lem:dissipation}
and~\ref{lem:zero-dissip}, as in Lemma~\ref{lem:cb-wr}, complex balance enters only through
Lemma~\ref{lem:regroup}.

\begin{lemma}[Uniqueness in each compatibility class]\label{lem:uniqueness}
Let $z, \hat z \in \Rpos$ with $f_\kappa(z) = f_\kappa(\hat z) = 0$ and $z - \hat z \in S$. Then
$z = \hat z$.
\end{lemma}

\begin{proof}
Put $u = \log z - \log \hat z$. By Lemma~\ref{lem:zero-dissip}, applied to $z$ and to $\hat z$, for
every $e \in E$
\[
  \langle u, y'_e - y_e \rangle
  = \langle \log z - \log c, y'_e - y_e \rangle - \langle \log \hat z - \log c, y'_e - y_e \rangle = 0 .
\]
So the linear functional $v \mapsto \langle u, v\rangle$ vanishes on every reaction vector, hence on
$S$, and in particular at $z - \hat z$:
\[
  \sum_{i=1}^d (\log z_i - \log \hat z_i)(z_i - \hat z_i) = 0 .
\]
The logarithm is strictly increasing, so each term is nonnegative, and positive if $z_i \ne \hat z_i$.
Hence $z_i = \hat z_i$ for every $i$.
\end{proof}

A point $z \in \R^d$ is a \emph{cluster point} of a map $x \colon \R \to \R^d$ as $t \to \infty$ if for
every $\rho > 0$ and every $T \in \R$ there is $t \ge T$ with $\|x(t) - z\| < \rho$.

\begin{lemma}[Descent \cite{BitMiracle26}]\label{lem:descent}
Let $x$ be a global forward solution starting at some $x_0 \in \R^d$, and suppose there are
$\varepsilon > 0$ and $B > 0$ such that $\varepsilon \le x_i(t) \le \varepsilon^{-1}$ and
$\|f_\kappa(x(t))\| \le B$ for all $t \ge 0$ and $i = 1, \dots, d$. Then $D(z) = 0$ for every cluster
point $z \in \Rpos$ of $x$ as $t \to \infty$.
\end{lemma}

\begin{proof}
For $s \ge 0$ we have $x(s) \in \Rpos$, so by Lemma~\ref{lem:hj-props}(b) the function
$W(s) = V(x(s))$ has derivative $D(x(s))$ at every $s \ge 0$, and $D(x(s)) \le 0$ by
Lemma~\ref{lem:dissipation}. By the mean value theorem $W$ is non-increasing on $[0, \infty)$, and
$W \ge 0$ there by Lemma~\ref{lem:hj-props}(a). Let $m = \inf_{s \ge 0} W(s)$.

Suppose $D(z) \ne 0$. Then $D(z) < 0$ by Lemma~\ref{lem:dissipation}; put $\mu = -D(z)/2 > 0$. By
Lemma~\ref{lem:hj-props}(c) there is $\rho > 0$ such that $D(w) < -\mu$ for every $w \in \Rpos$ with
$\|w - z\| < \rho$. Put $\tau = \rho/(2B)$. Choose $T \ge 0$ with $W(T) < m + \mu\tau$, and then, as
$z$ is a cluster point, $t \ge T$ with $\|x(t) - z\| < \rho/2$. For $s \in [t, t + \tau]$ the speed
bound and the mean value inequality give $\|x(s) - x(t)\| \le B(s - t) \le B\tau = \rho/2$, so
$\|x(s) - z\| < \rho$ and $D(x(s)) < -\mu$. The mean value theorem on $[t, t + \tau]$ now gives
$W(t + \tau) \le W(t) - \mu\tau$, and since $W$ is non-increasing,
\[
  W(t + \tau) \le W(t) - \mu\tau \le W(T) - \mu\tau < m ,
\]
which contradicts the definition of $m$.
\end{proof}

The classical alternative is LaSalle's invariance principle, which uses continuous dependence on
initial data. The descent argument needs only the speed bound, and uses neither continuous dependence
nor uniqueness of solutions.

\begin{theorem}[Shah--Guo \cite{ShahGuo26}]\label{thm:shahguo}
Let $N$ be a reaction network, let $\kappa_e > 0$ for all $e \in E$, and suppose the system is complex
balanced at some $c \in \Rpos$. Then for every $x_0 \in \Rpos$ the conclusions (a)--(d) of
Theorem~\ref{thm:main-precise} hold for $N$ and $\kappa$.
\end{theorem}

\begin{proof}
If $d = 0$, then $\R^d = \{0\}$. Take $\bar x = x_0$: every condition in (a) and (b) holds trivially,
the constant map $t \mapsto x_0$ is a global forward solution, and every map $\R \to \R^0$ is constant
and converges to $\bar x$.

Let $d \ge 1$, and take $\varepsilon$, $K$ and $B$ from Corollary~\ref{cor:container}. We first show:
\begin{itemize}[leftmargin=2em]
\item[$(\ast)$] if $x$ is a global forward solution starting at $x_0$ and $z \in K$ is a cluster point
  of $x$, then $z \in \Rpos$, $f_\kappa(z) = 0$ and $z - x_0 \in S$.
\end{itemize}
Indeed, $x(t) \in K$ for $t \ge 0$ by Corollary~\ref{cor:container}(c), which gives
$\varepsilon \le x_i(t) \le \varepsilon^{-1}$ and, by Corollary~\ref{cor:container}(d),
$\|f_\kappa(x(t))\| \le B$. Also $z \in K \subseteq \Rpos$. Lemma~\ref{lem:descent} gives $D(z) = 0$,
Lemma~\ref{lem:zero-dissip} gives $f_\kappa(z) = 0$, and $z \in K \subseteq x_0 + S$.

By Corollary~\ref{cor:container}(b) there is a global forward solution $x^{(1)}$ starting at $x_0$.
The points $x^{(1)}(n)$, $n \in \N$, lie in the compact set $K$, so a subsequence converges to some
$\bar x \in K$, and $\bar x$ is a cluster point of $x^{(1)}$.

(a) Apply $(\ast)$ to $x^{(1)}$ and $\bar x$.

(b) If $z \in \Rpos$, $f_\kappa(z) = 0$ and $z - x_0 \in S$, then
$z - \bar x = (z - x_0) - (\bar x - x_0) \in S$, and Lemma~\ref{lem:uniqueness} gives $z = \bar x$.

(c) This is Corollary~\ref{cor:container}(b).

(d) Let $x$ be a global forward solution starting at $x_0$. By $(\ast)$ and (b), every cluster point of
$x$ in $K$ equals $\bar x$. Suppose $x(t)$ does not converge to $\bar x$. Then there are $\rho > 0$ and
times $t_n \ge 0$ with $t_n \to \infty$ and $\|x(t_n) - \bar x\| \ge \rho$. These points lie in $K$,
so a subsequence converges to some $z \in K$ with $\|z - \bar x\| \ge \rho$. This $z$ is a cluster
point of $x$ in $K$ other than $\bar x$, a contradiction.
\end{proof}

\subsection{Completion of the proof}\label{sec:completion}

\begin{proof}[Proof of Theorem~\ref{thm:main-precise}]
By Corollary~\ref{cor:cb-state}, $N$ is complex balanced at some $c \in \Rpos$.
Theorem~\ref{thm:shahguo} now gives $\bar x$ with properties (a)--(d) for $N$.
\end{proof}

\begin{remark}
Deficiency zero is used only in Step~1, and weak reversibility only in Steps~1 and~2. The uniqueness half of the deficiency
zero theorem, which \texttt{crnt-lean} also proves, is not needed: uniqueness of the positive equilibrium
in each class comes from Theorem~\ref{thm:shahguo}.
\end{remark}

\subsection{Stability}\label{sec:stability}

Recall that $\|\cdot\|$ is the maximum norm on $\R^d$, which is the norm of the Lean statements; since
all norms on $\R^d$ are equivalent, the stability notions below do not depend on this choice. In this
subsection $\delta$ denotes a radius, not the deficiency.

\begin{proposition}\label{prop:cb-stability}
Let $N$ be a reaction network, let $\kappa_e > 0$ for all $e \in E$, suppose the system is complex
balanced at some $c \in \Rpos$, and let $\bar x \in \Rpos$ with $f_\kappa(\bar x) = 0$.
\begin{enumerate}[label=(\alph*)]
\item The system is complex balanced at $\bar x$.
\item For every $\varepsilon > 0$ there is $\delta > 0$ such that every global forward solution $x$
  starting at a point $x_0 \in \Rpos$ with $\|x_0 - \bar x\| < \delta$ satisfies
  $\|x(t) - \bar x\| < \varepsilon$ for all $t \ge 0$.
\item Every global forward solution starting at a point $x_0 \in \Rpos$ with $x_0 - \bar x \in S$
  converges to $\bar x$.
\end{enumerate}
\end{proposition}

\begin{proof}
(a) This is due to Horn and Jackson \cite{HJ72}. By Lemma~\ref{lem:zero-dissip}, at the positive
equilibrium $\bar x$ the quantity $\langle y'_e - y_e, \log \bar x - \log c\rangle$ vanishes for every
reaction $e$, where the logarithm is taken componentwise. Hence
$\kappa_e \bar x^{y_e} = \kappa_e c^{y_e} \exp\langle \eta, \log \bar x - \log c\rangle$ whenever $\eta$
is the source or the target of $e$, and both sides of \eqref{eq:cb} at $\eta$ for the state $\bar x$ are
the corresponding sides for $c$ multiplied by the same factor.

(b) If $d = 0$, the state space is a single point and there is nothing to prove; let $d \ge 1$. By (a)
and Lemma~\ref{lem:dissipation}, applied with $\bar x$ in place of $c$, the Horn--Jackson function
centred at $\bar x$, $V(x) = \sum_i \bigl(x_i(\log x_i - \log \bar x_i) - x_i + \bar x_i\bigr)$, does
not increase along solutions that stay in $\Rpos$ (Lemma~\ref{lem:hj-props}), and by
Lemma~\ref{lem:cb-wr} and Theorem~\ref{thm:persistence} every global forward solution from a positive
state stays in $\Rpos$. On $\Rpos$, $V \ge 0$ with equality only at $\bar x$. Choose
$0 < r \le \varepsilon$ such that the closed ball of radius $r$ around $\bar x$ lies in $\Rpos$; then
$V$ has a positive minimum $m$ on the sphere of radius $r$. Choose $0 < \delta \le r$ such that $V < m$
on the ball of radius $\delta$. A solution starting in that ball keeps $V < m$, so by the intermediate
value theorem it never reaches the sphere, and it stays within $r \le \varepsilon$ of $\bar x$.

(c) By Theorem~\ref{thm:shahguo}, the class of $x_0$ contains exactly one positive equilibrium, and
every global forward solution from $x_0$ converges to it. Since $\bar x - x_0 \in S$, that equilibrium
is $\bar x$.
\end{proof}

\begin{corollary}[Stability]\label{cor:stability}
Let $N$ be a reaction network that is weakly reversible and has deficiency zero, let $\kappa_e > 0$ for
all $e \in E$, and let $\bar x \in \Rpos$ with $f_\kappa(\bar x) = 0$; for instance, $\bar x$ is the
equilibrium given by Theorem~\ref{thm:main} in some positive compatibility class. Then $\bar x$ is
asymptotically stable relative to its class:
\begin{enumerate}[label=(\alph*)]
\item for every $\varepsilon > 0$ there is $\delta > 0$ such that every global forward solution $x$
  starting at a point $x_0 \in \Rpos$ with $x_0 - \bar x \in S$ and $\|x_0 - \bar x\| < \delta$
  satisfies $\|x(t) - \bar x\| < \varepsilon$ for all $t \ge 0$;
\item every global forward solution starting at a point $x_0 \in \Rpos$ with $x_0 - \bar x \in S$
  converges to $\bar x$.
\end{enumerate}
\end{corollary}

\begin{proof}
By Corollary~\ref{cor:cb-state}, $N$ is complex balanced at some $c \in \Rpos$.
Proposition~\ref{prop:cb-stability}(b), restricted to initial states in the class of $\bar x$, gives (a),
and Proposition~\ref{prop:cb-stability}(c) gives (b).
\end{proof}

\begin{remark}
Proposition~\ref{prop:cb-stability}(b) gives Lyapunov stability with respect to all positive initial
states, not only those in the class of $\bar x$. The Lean statement of Corollary~\ref{cor:stability} has
only the class-relative form, which is the form of the classical deficiency zero theorem; the stronger
form is formalized at the complex-balanced level only.
\end{remark}

\section{Lean Formalization}\label{sec:formal}

\subsection{Scope}\label{sec:scope}

Theorem~\ref{thm:main} and Corollary~\ref{cor:stability} are formalized in Lean~4 \cite{Lean4} with
Mathlib \cite{Mathlib}, and every numbered result of Section~\ref{sec:proof} has a Lean counterpart, in a
few cases only as a step inside a larger proof or in part (Table~\ref{tab:corr} and
Section~\ref{sec:corr}). The formal proof uses two upstream libraries, imported as Lake dependencies
without copying any of their code, and the files written for this project.
\begin{itemize}[leftmargin=1.5em]
\item \texttt{crnt-lean} \cite{CRNTLean}, MIT License, supplies Step~1 (Section~\ref{sec:step-cb}).
\item \texttt{gac-complex-balanced} \cite{ShahGuo26}, Apache-2.0, supplies Steps~3 and~4
  (Sections~\ref{sec:step-persist} and~\ref{sec:step-hj}). Its complex-balanced part,
  \leanpath{GAC/ComplexBalanced/}, has 615 lines. It builds on BitMiracle's detailed-balanced development
  \cite{BitMiracle26}, from which it takes the Horn--Jackson function (\leanpath{GAC/DetailedBalance.lean},
  501 lines) and 71 persistence modules (7,900 lines) that BitMiracle adapted from OpenAI's
  formalization \cite{OpenAIPersistence}; BitMiracle's compact container
  (\leanpath{GAC/CompactClass.lean}, 52 lines) is stated for detailed balance, and Shah and Guo rebuild it
  for complex balance inside their convergence proof. The
  \lean{GAC} directory has 9,891 lines in all.
\item Five files written for this project \cite{ThisRepo} supply Step~2, the assembly, the stability
  results and the example. Line counts are for commit \lean{8921d6b}, first in total and then without
  comments and blank lines:
  \leanpath{lean/DZGAC/Bridge.lean} (155; 84), Definition~\ref{def:translation} and
  Lemma~\ref{lem:bridge}; \leanpath{lean/DZGAC/Main.lean} (66; 22), the main theorem;
  \leanpath{lean/DZGAC/Stability.lean} (245; 164), Proposition~\ref{prop:cb-stability};
  \leanpath{lean/DZGAC/StabilityDZ.lean} (55; 22), Corollary~\ref{cor:stability}; and
  \leanpath{lean/DZGAC/Examples.lean} (87; 55), Example~\ref{ex:cycle}. Together these are 608 lines, 347
  without comments and blank lines. The file \leanpath{lean/DZGAC/Imports.lean} (15 lines) only checks that
  the two libraries elaborate together.
\end{itemize}
Upstream line counts are \texttt{wc -l} at the pinned commits of Section~\ref{sec:verification}. The
declarations of \leanpath{lean/DZGAC/Stability.lean} are placed in the namespace \lean{GAC}, next to the
upstream notion \lean{GAC.\allowbreak IsComplexBalanced}, but are written for this project; three short
proofs in it follow upstream proofs closely, and each says which one in its documentation.

\subsection{Formal statement of the main theorem}\label{sec:formal-statement}

The main theorem is \lean{DZGAC.deficiency\_\allowbreak zero\_\allowbreak global\_\allowbreak stability}
in \leanpath{lean/DZGAC/Main.lean}. Its statement, with the proof omitted, is
\begin{Verbatim}
theorem deficiency_zero_global_stability
    (N : ReactionNetwork d) (κ : Reaction N → ℝ) (hκ : ∀ e, 0 < κ e)
    (hwr : WeaklyReversible N) (hδ : (toCRNT N).DeficiencyZero)
    (x0 : Fin d → ℝ) (hx0 : PositiveState x0) :
    ∃ xbar : Fin d → ℝ,
      PositiveState xbar ∧ massAction N κ xbar = 0 ∧
      xbar - x0 ∈ GAC.stoichSubspace N ∧
      (∀ z : Fin d → ℝ, PositiveState z → massAction N κ z = 0 →
        z - x0 ∈ GAC.stoichSubspace N → z = xbar) ∧
      (∃ x : ℝ → (Fin d → ℝ), IsGlobalForwardSolution N κ x0 x) ∧
      ∀ x : ℝ → (Fin d → ℝ), IsGlobalForwardSolution N κ x0 x →
        Tendsto x atTop (nhds xbar)
\end{Verbatim}
The source writes \lean{$\mathcal{N}$ xbar}, Mathlib's notation for \lean{nhds xbar}. The conclusion is copied
from Theorem~\ref{thm:shahguo}; only the hypotheses differ. The Lean kernel checks that the proof
establishes exactly this statement; whether the statement expresses Theorem~\ref{thm:main-precise} then
depends only on the definitions it uses, which read as follows.
\begin{itemize}[leftmargin=1.5em]
\item \lean{ReactionNetwork d}, \lean{Reaction N}, \lean{WeaklyReversible}, \lean{massAction},
  \lean{PositiveState} and \lean{IsGlobalForwardSolution} are in the namespace \lean{GAC.Persistence},
  file \leanpath{lean/GAC/Persistence/Model/Network.lean} of \cite{ShahGuo26}; they are OpenAI's
  definitions \cite{OpenAIPersistence} as adapted by BitMiracle \cite{BitMiracle26}. A network is a
  finite set of complexes and a finite set of reactions between them with source different from target
  (Definition~\ref{def:network}); \lean{WeaklyReversible N} asks for a path of positive length
  (\lean{Relation.TransGen}) from the target of each reaction back to its source;
  \lean{massAction N κ} is $f_\kappa$; \lean{PositiveState x} means $x \in \Rpos$; and
  \lean{IsGlobalForwardSolution N κ x0 x} is Definition~\ref{def:solution}.
\item \lean{GAC.stoichSubspace N}, in \leanpath{lean/GAC/DetailedBalance.lean} of \cite{ShahGuo26} (from
  \cite{BitMiracle26}), is the span of the reaction vectors $y'_e - y_e$.
\item \lean{toCRNT N}, in \leanpath{lean/DZGAC/Bridge.lean}, is the translation $\iota N$ of
  Definition~\ref{def:translation}.
\item \lean{CRNT.Network.DeficiencyZero}, in \leanpath{CRNT/Deficiency/Definition.lean} of \cite{CRNTLean}, is
  $n - \ell - s = 0$ computed in $\mathbb{Z}$, where $n$ is the number of sources and targets of
  reactions, $\ell$ the number of classes of the linkage relation on them, and $s$ the dimension of the
  stoichiometric subspace.
\end{itemize}
With these readings the first three conjuncts say that $\bar x$ is a positive equilibrium in
$x_0 + S$, the fourth that it is the only one, and the last two are Theorem~\ref{thm:main-precise}(c)
and (d).

Corollary~\ref{cor:stability} is
\lean{DZGAC.deficiency\_\allowbreak zero\_\allowbreak asymptotically\_\allowbreak stable\_\allowbreak in\_\allowbreak class}
in \leanpath{lean/DZGAC/StabilityDZ.lean}, with the same hypotheses as the main theorem:
\begin{Verbatim}
theorem deficiency_zero_asymptotically_stable_in_class
    (N : ReactionNetwork d) (κ : Reaction N → ℝ) (hκ : ∀ e, 0 < κ e)
    (hwr : WeaklyReversible N) (hδ : (toCRNT N).DeficiencyZero)
    {xbar : Fin d → ℝ} (hxbar : PositiveState xbar)
    (hfbar : massAction N κ xbar = 0) :
    (∀ ε > 0, ∃ δ > 0, ∀ x0 : Fin d → ℝ, PositiveState x0 →
      x0 - xbar ∈ GAC.stoichSubspace N → ‖x0 - xbar‖ < δ →
      ∀ x : ℝ → (Fin d → ℝ), IsGlobalForwardSolution N κ x0 x →
        ∀ t : ℝ, 0 ≤ t → ‖x t - xbar‖ < ε) ∧
    (∀ x0 : Fin d → ℝ, PositiveState x0 → x0 - xbar ∈ GAC.stoichSubspace N →
      ∀ x : ℝ → (Fin d → ℝ), IsGlobalForwardSolution N κ x0 x →
        Tendsto x atTop (nhds xbar))
\end{Verbatim}
Here the norm is Mathlib's norm on \lean{Fin d → ℝ}, the maximum norm. The two conjuncts are
Corollary~\ref{cor:stability}(a) and (b).

\subsection{Correspondence with the paper}\label{sec:corr}

Table~\ref{tab:corr} lists, for each numbered result, the Lean declarations that state or prove it
and who wrote them. The file and line of each declaration at the pinned commits are recorded in
\leanpath{docs/PAPER_MAPPING.md} in the repository. The formal proof follows Section~\ref{sec:proof},
with the following departures.

\begin{itemize}[leftmargin=1.5em]
\item \emph{Step~1.} \texttt{crnt-lean} states Theorem~\ref{thm:dz-cb} for its own networks: the
  species form a finite type, rate constants are bundled with their positivity, the deficiency is computed
  in $\mathbb{Z}$, and complex balance is required at the complexes of the network only. The formal proof
  of Lemma~\ref{lem:dz-rows}(c) goes through the identity of Remark~\ref{rem:dz-defect} rather than
  through the count $s = n - \ell$. \texttt{crnt-lean} defines the entries of $A_\kappa$ by
  an explicit formula and proves that they represent the kinetic map. Three steps are proved inside
  larger declarations rather than stated separately: the strict positivity of an entry along a reaction,
  used in the proof of Lemma~\ref{lem:dz-positive-kernel}, the invariance of the total mass of a linkage
  class in the same proof, and the identity $\Psi(\exp p) = (b_\eta e^{\psi_\eta})_\eta$ in the proof of
  Theorem~\ref{thm:dz-cb}.
\item \emph{Step~2.} Lemma~\ref{lem:bridge}(b) is formalized for the stoichiometric subspace and for the
  inclusion of the complexes of $\iota N$ in the listed complexes of $N$; the reason the linkage classes
  need no separate lemma is given after the lemma. Corollary~\ref{cor:cb-state} is not a separate
  declaration: its proof is the first step of the proofs of the main theorem and of the stability
  corollary.
\item \emph{Step~3.} The formal proof of Lemma~\ref{lem:regroup} regroups over the listed
  complexes of the network, a finite superset of $\C$. Lemma~\ref{lem:class-invariance} is proved with the dual annihilator
  of $S$ in place of $S^\perp$. Corollary~\ref{cor:container} has no complex-balanced declaration of its
  own: the formal proof of Theorem~\ref{thm:shahguo} constructs the same container inside
  \lean{IsComplexBalanced.\allowbreak global\_\allowbreak convergence}
  (\leanpath{GAC/ComplexBalanced/Convergence.lean}, lines~139--153) and states the speed bound along
  solutions; the stand-alone declaration with these conclusions,
  \lean{exists\_\allowbreak compact\_\allowbreak class\_\allowbreak container}, assumes detailed balance.
\item \emph{Step~4.} The functions $L_\eta$, $V$ and $D$ are formalized as total functions on $\R^d$
  under Mathlib's convention $\log 0 = 0$; every step of the proof that needs the ordinary logarithm is
  applied at positive states, so values outside $\Rpos$ never matter. Lemmas~\ref{lem:dissipation}
  and~\ref{lem:zero-dissip} are each assembled from several declarations. The formal version of
  Lemma~\ref{lem:descent} is proved under the hypothesis that $D \le 0$ on $\Rpos$ and then specialized.
  In the proof of Theorem~\ref{thm:shahguo}, the cluster point of $x^{(1)}$ and the convergence in (d)
  come from Mathlib's results on cluster points in compact sets rather than from subsequences.
\item \emph{Stability.} The formal proof of Proposition~\ref{prop:cb-stability}(b) treats $d = 0$
  separately, as Theorem~\ref{thm:persistence} assumes $d \ge 1$.
\end{itemize}

The following are not formalized: the reduction of Remark~\ref{rem:parallel}; the description of the equilibria and the explicit
formula for $\bar x$ in Example~\ref{ex:cycle}, and Examples~\ref{ex:two-classes}--\ref{ex:hypotheses}; and the discussions in
Sections~\ref{sec:hypotheses}--\ref{sec:limitations}. The barrier construction summarized after
Theorem~\ref{thm:persistence} is formalized upstream and only summarized here.

{\small
\begin{longtable}{@{}>{\raggedright\arraybackslash}p{0.21\linewidth}>{\raggedright\arraybackslash}p{0.55\linewidth}>{\raggedright\arraybackslash}p{0.18\linewidth}@{}}
\caption{Numbered results and the Lean declarations that state or prove them, in whole or, where
noted, in part. Names of \texttt{crnt-lean}
declarations are relative to the namespace \lean{CRNT.Network} and all other names relative to
\lean{GAC}, except names beginning with \lean{CRNT.}, \lean{GAC.} or \lean{DZGAC.}, which are full
names. The last column says who wrote the declaration; ``this work'' means the files listed in
Section~\ref{sec:scope}.}\label{tab:corr}\\
\toprule
Paper & Lean declarations & Written by \\
\midrule
\endfirsthead
\toprule
Paper & Lean declarations & Written by \\
\midrule
\endhead
\bottomrule
\endlastfoot
Theorems~\ref{thm:main}, \ref{thm:main-precise} & \lean{DZGAC.deficiency\_\allowbreak zero\_\allowbreak global\_\allowbreak stability} & this work \\
Theorem~\ref{thm:dz-cb} & \lean{exists\_\allowbreak isComplexBalanced} & \texttt{crnt-lean} \\
Lemma~\ref{lem:dz-cb-kernel} & \lean{kineticMap\_\allowbreak complexMonomial\_\allowbreak apply}, \lean{isComplexBalanced\_\allowbreak iff\_\allowbreak kineticMap} & \texttt{crnt-lean} \\
Lemma~\ref{lem:dz-kinetic} & \lean{kineticMap\_\allowbreak sum\_\allowbreak eq\_\allowbreak zero}, \lean{CRNT.\allowbreak PositiveKernel.\allowbreak kmat\_\allowbreak colsum}, \lean{CRNT.\allowbreak PositiveKernel.\allowbreak kmat\_\allowbreak offdiag\_\allowbreak nonneg}, \lean{CRNT.\allowbreak PositiveKernel.\allowbreak kmat\_\allowbreak diag\_\allowbreak lb}, \lean{CRNT.\allowbreak PositiveKernel.\allowbreak kmat\_\allowbreak blockdiag} & \texttt{crnt-lean} \\
Lemma~\ref{lem:dz-stochastic} & \lean{CRNT.\allowbreak exists\_\allowbreak nonneg\_\allowbreak mulVec\_\allowbreak fixed\_\allowbreak invariant}, \lean{CRNT.\allowbreak pos\_\allowbreak of\_\allowbreak supportReaches\_\allowbreak pos} & \texttt{crnt-lean} \\
Lemma~\ref{lem:dz-wr-linked} & \lean{WeaklyReversible.\allowbreak reaches\_\allowbreak of\_\allowbreak linked} & \texttt{crnt-lean} \\
Lemma~\ref{lem:dz-positive-kernel} & \lean{CRNT.\allowbreak PositiveKernel.\allowbreak weaklyReversible\_\allowbreak exists\_\allowbreak positive\_\allowbreak kernelVector} & \texttt{crnt-lean} \\
Lemma~\ref{lem:dz-incidence} & \lean{incidenceTranspose\_\allowbreak apply}, \lean{ker\_\allowbreak incidenceTranspose}, \lean{incidenceRank\_\allowbreak eq} & \texttt{crnt-lean} \\
Lemma~\ref{lem:dz-rows} & \lean{complexTranspose\_\allowbreak apply}, \lean{stoichTranspose\_\allowbreak apply}, \lean{range\_\allowbreak stoichTranspose\_\allowbreak le}, \lean{finrank\_\allowbreak range\_\allowbreak stoichTranspose}, \lean{finrank\_\allowbreak range\_\allowbreak incidenceTranspose}, \lean{range\_\allowbreak stoichTranspose\_\allowbreak eq} & \texttt{crnt-lean} \\
Remark~\ref{rem:dz-defect} & \lean{incidenceRank\_\allowbreak eq\_\allowbreak stoichRank\_\allowbreak add}, \lean{deficiencyInt\_\allowbreak eq\_\allowbreak finrank\_\allowbreak deficiencySubspace}, \lean{deficiencyZero\_\allowbreak iff\_\allowbreak deficiencySubspace\_\allowbreak eq\_\allowbreak bot} & \texttt{crnt-lean} \\
Lemma~\ref{lem:dz-scaling} & \lean{kineticMap\_\allowbreak scale\_\allowbreak eq\_\allowbreak zero} & \texttt{crnt-lean} \\
Definition~\ref{def:translation} & \lean{DZGAC.toCRNT}, \lean{DZGAC.toRates} & this work \\
Lemma~\ref{lem:bridge}(a) & \lean{DZGAC.weaklyReversible\_\allowbreak toCRNT\_\allowbreak iff} & this work \\
Lemma~\ref{lem:bridge}(b) & \lean{DZGAC.stoichSubspace\_\allowbreak toCRNT}, \lean{DZGAC.complexes\_\allowbreak toCRNT\_\allowbreak subset} (in part; see Section~\ref{sec:bridge}) & this work \\
Lemma~\ref{lem:bridge}(c) & \lean{DZGAC.massActionVectorField\_\allowbreak toCRNT} & this work \\
Lemma~\ref{lem:bridge}(d) & \lean{DZGAC.isComplexBalanced\_\allowbreak of\_\allowbreak toCRNT} & this work \\
Corollary~\ref{cor:cb-state} & first step of the proofs of the main theorem and of the stability corollary & this work \\
Lemma~\ref{lem:regroup} & \lean{IsComplexBalanced.\allowbreak sum\_\allowbreak flux\_\allowbreak mul\_\allowbreak sub\_\allowbreak eq\_\allowbreak zero} & Shah--Guo \\
Lemma~\ref{lem:cb-wr} & \lean{IsComplexBalanced.\allowbreak weaklyReversible} & Shah--Guo \\
Theorem~\ref{thm:persistence} & \lean{GAC.Persistence.\allowbreak bounded\_\allowbreak persistent\_\allowbreak of\_\allowbreak weaklyReversible} & OpenAI, adapted by BitMiracle \\
Lemma~\ref{lem:class-invariance} & \lean{sol\_\allowbreak mem\_\allowbreak class} & BitMiracle \\
Corollary~\ref{cor:container} & inside \lean{IsComplexBalanced.\allowbreak global\_\allowbreak convergence}; detailed-balanced form \lean{exists\_\allowbreak compact\_\allowbreak class\_\allowbreak container} & Shah--Guo; BitMiracle \\
Lemma~\ref{lem:hj-props} & \lean{lyap\_\allowbreak nonneg}, \lean{hasDerivAt\_\allowbreak lyap}, \lean{continuousAt\_\allowbreak dissip} & BitMiracle \\
Lemma~\ref{lem:dissipation} & \lean{dissip\_\allowbreak eq\_\allowbreak sum}; \lean{dissip\_\allowbreak eq\_\allowbreak sum\_\allowbreak flux}, \lean{exp\_\allowbreak mul\_\allowbreak sub\_\allowbreak le\_\allowbreak exp\_\allowbreak sub\_\allowbreak exp}, \lean{exp\_\allowbreak mul\_\allowbreak sub\_\allowbreak lt\_\allowbreak exp\_\allowbreak sub\_\allowbreak exp}, \lean{IsComplexBalanced.\allowbreak dissip\_\allowbreak nonpos}, \lean{IsComplexBalanced.\allowbreak gap\_\allowbreak zero\_\allowbreak of\_\allowbreak dissip\_\allowbreak eq\_\allowbreak zero} & BitMiracle; Shah--Guo \\
Lemma~\ref{lem:zero-dissip} & \lean{dissip\_\allowbreak eq\_\allowbreak zero\_\allowbreak of\_\allowbreak massAction\_\allowbreak eq\_\allowbreak zero}; \lean{IsComplexBalanced.\allowbreak gap\_\allowbreak zero\_\allowbreak of\_\allowbreak dissip\_\allowbreak eq\_\allowbreak zero}, \lean{IsComplexBalanced.\allowbreak massAction\_\allowbreak eq\_\allowbreak zero\_\allowbreak of\_\allowbreak gap} & BitMiracle; Shah--Guo \\
Lemma~\ref{lem:uniqueness} & \lean{IsComplexBalanced.\allowbreak eq\_\allowbreak of\_\allowbreak equilibria} & Shah--Guo \\
Lemma~\ref{lem:descent} & \lean{IsComplexBalanced.\allowbreak dissip\_\allowbreak eq\_\allowbreak zero\_\allowbreak of\_\allowbreak mapClusterPt} & Shah--Guo, adapted from BitMiracle \\
Theorem~\ref{thm:shahguo} & \lean{global\_\allowbreak attractor\_\allowbreak conjecture\_\allowbreak complex\_\allowbreak balanced}, \lean{IsComplexBalanced.\allowbreak global\_\allowbreak convergence} & Shah--Guo, adapted from BitMiracle \\
Proposition~\ref{prop:cb-stability}(a) & \lean{IsComplexBalanced.\allowbreak of\_\allowbreak equilibrium} & this work \\
Proposition~\ref{prop:cb-stability}(b) & \lean{IsComplexBalanced.\allowbreak lyapunov\_\allowbreak stable} & this work \\
Proposition~\ref{prop:cb-stability}(c) & \lean{IsComplexBalanced.\allowbreak asymptotically\_\allowbreak stable\_\allowbreak in\_\allowbreak class} (second part) & this work \\
Corollary~\ref{cor:stability} & \lean{DZGAC.deficiency\_\allowbreak zero\_\allowbreak asymptotically\_\allowbreak stable\_\allowbreak in\_\allowbreak class} & this work \\
Example~\ref{ex:cycle} & \lean{DZGAC.Examples.\allowbreak cycle\_\allowbreak global\_\allowbreak stability}, \lean{DZGAC.Examples.\allowbreak cycle\_\allowbreak weaklyReversible}, \lean{DZGAC.Examples.\allowbreak cycle\_\allowbreak deficiencyZero} & this work \\
Examples~\ref{ex:two-classes}--\ref{ex:hypotheses} & not formalized & \\
\end{longtable}}

\subsection{Verification and reproducibility}\label{sec:verification}

The project is available at \url{https://github.com/hllqkb/deficiency-zero-gac}; the version described
here is tagged \lean{v1.0}, and its Lean sources are those of commit \lean{8921d6b}, unchanged since. It pins
Lean~4.34.1 in \leanpath{lean/lean-toolchain} and, in \leanpath{lean/lakefile.lean}, Mathlib at commit
\lean{d13f23b723b8a846827a245b89c10fc7d3f11612}, \texttt{gac-complex-balanced} at commit
\lean{b86bb99f347f8acd51f13a607a3beeee2dc3a667}, and \texttt{crnt-lean} at commit
\lean{7386777488a41efd92e6abc2bccf889fb611660e}. Both libraries are thus built on one toolchain and one
Mathlib. \texttt{crnt-lean} itself pins the Mathlib tag \lean{v4.34.0}; GitHub's comparison of the two
shows that \lean{d13f23b} is \lean{v4.34.0} plus one commit that changes only the file
\lean{lean-toolchain}, so both libraries are checked against the same Mathlib sources. In the
\leanpath{lean/} directory, \lean{lake exe cache get} followed by \lean{lake build} compiles the project,
and \lean{lake env lean Audit.lean} prints the axioms of the declarations listed in
\leanpath{lean/Audit.lean}.

The repository's continuous integration (GitHub Actions, workflow \lean{build.yml}) checks out the
repository afresh, restores the directory \leanpath{lean/.lake}, which holds the built dependencies and
the outputs of earlier builds, from a cache keyed by the lakefile and the toolchain, and runs
\lean{lake build}, which rebuilds every module whose sources or imports changed. It fails if the build log reports a declaration of this package that uses
\lean{sorry}, and runs \lean{\#print axioms} on every declaration listed in \leanpath{lean/Audit.lean},
failing unless each reports exactly \lean{[propext, Classical.choice, Quot.sound]}.
The run of this workflow on commit \lean{8921d6b} of the main branch, completed on 6~December~2026
(\url{https://github.com/hllqkb/deficiency-zero-gac/actions/runs/47625153174}), built 9,038 jobs without
error, found no \lean{sorry} in this package, and printed exactly
\lean{[propext, Classical.choice, Quot.sound]} for each of the ten declarations in
\leanpath{lean/Audit.lean}: the main theorem
\lean{DZGAC.deficiency\_\allowbreak zero\_\allowbreak global\_\allowbreak stability}, the corollary
\lean{DZGAC.deficiency\_\allowbreak zero\_\allowbreak asymptotically\_\allowbreak stable\_\allowbreak in\_\allowbreak class},
the four declarations of \leanpath{lean/DZGAC/Stability.lean} (\lean{of\_\allowbreak equilibrium},
\lean{lyapunov\_\allowbreak stable}, \lean{lyapunov\_\allowbreak stable\_\allowbreak in\_\allowbreak class} and
\lean{asymptotically\_\allowbreak stable\_\allowbreak in\_\allowbreak class}, each in the namespace
\lean{GAC.\allowbreak IsComplexBalanced}), the example theorems
\lean{DZGAC.Examples.cycle\_\allowbreak global\_\allowbreak stability} and
\lean{DZGAC.Examples.cycle\_\allowbreak deficiencyZero}, and the upstream theorems
\lean{GAC.global\_\allowbreak attractor\_\allowbreak conjecture\_\allowbreak complex\_\allowbreak balanced}
and \lean{CRNT.\allowbreak Network.\allowbreak deficiencyZeroTheorem}. Since \lean{\#print axioms}
reports every axiom used transitively, the line for the main theorem and the corollary also covers the
upstream results their proofs use, including every upstream declaration in Table~\ref{tab:corr} on
which they depend. The dependencies are pinned to the commits listed above. A scan of the six Lean files of this project finds no \lean{sorry},
\lean{admit}, \lean{axiom} declaration, \lean{unsafe} declaration, \lean{native\_decide},
\lean{implemented\_by} or \lean{extern}. No independent kernel replay, for example with
\lean{leanchecker}, has been run for this project.

\paragraph{Trusted base.}
We rely on Lean's kernel, on the Mathlib definitions used in the statement, and on the faithfulness of
the definitions in the statement. The deficiency is \texttt{crnt-lean}'s, applied to the translated network
$\iota N$; network, weak reversibility, vector field and global forward solution are those of OpenAI's model
as adapted by BitMiracle and used by Shah and Guo, and the stoichiometric subspace is BitMiracle's. The
upstream proofs, in particular the roughly 7,900 lines of persistence modules \cite{BitMiracle26}, are
trusted through the kernel check, not through a line-by-line review.
P.~Huang checked the definitions used in the statement by hand against the classical definitions, as
stated in Definitions~\ref{def:network}--\ref{def:solution}, in December 2026.

\section{Examples and Discussion}\label{sec:discussion}

\subsection{Examples}\label{sec:examples}

Throughout, $\kappa_1, \kappa_2, \dots > 0$ are arbitrary, and lower-case letters denote the
concentrations of the corresponding species.

\begin{example}[A cycle]\label{ex:cycle}
Consider $A \xrightarrow{\kappa_1} B \xrightarrow{\kappa_2} C \xrightarrow{\kappa_3} A$. There are $n = 3$
complexes in $\ell = 1$ linkage class, $S = \{v : v_A + v_B + v_C = 0\}$ has $s = 2$, so $\delta = 0$,
and the network is weakly reversible. The positive equilibria are the points with
$\kappa_1 a = \kappa_2 b = \kappa_3 c$, and each is complex balanced. In the positive class $\{a + b + c = T\} \cap \R^3_{>0}$ the
equilibrium is $\bar x = \lambda\,(\kappa_1^{-1}, \kappa_2^{-1}, \kappa_3^{-1})$ with
$\lambda = T/(\kappa_1^{-1} + \kappa_2^{-1} + \kappa_3^{-1})$, and by Theorem~\ref{thm:main} every
positive trajectory in the class converges to it. The network is not reversible, so it is not detailed
balanced for any rates and the BitMiracle theorem does not apply; Shah and Guo treat it for unit rates
\cite{ShahGuo26}.
\end{example}

\begin{example}[Two linkage classes]\label{ex:two-classes}
Consider the network on species $A, B, C, D, E$
\[
  A \underset{\kappa_2}{\overset{\kappa_1}{\rightleftharpoons}} 2B, \qquad
  A + C \xrightarrow{\kappa_3} D \xrightarrow{\kappa_4} B + E \xrightarrow{\kappa_5} A + C .
\]
It has $n = 5$ complexes and $\ell = 2$ linkage classes. The reaction vectors $2B - A$, $D - A - C$ and
$B + E - D$ are linearly independent (only the second involves $C$ and only the third involves $E$),
and the vectors of the cycle sum to zero, so $s = 3$ and $\delta = 0$. The network is weakly reversible
but not reversible. Its positive equilibria are the points with
\[
  \kappa_1 a = \kappa_2 b^2, \qquad \kappa_3 a c = \kappa_4 d = \kappa_5 b e,
\]
a two-parameter family, and each is complex balanced. The quantities $c + d + e$ and
$2a + b + 2d + e$ are conserved, and $S^\perp$ is spanned by $(0,0,1,1,1)$ and $(2,1,0,2,1)$. By
Theorem~\ref{thm:main}, for all positive rate constants each positive class
$\{c + d + e = T_1,\ 2a + b + 2d + e = T_2\} \cap \R^5_{>0}$ contains exactly one positive equilibrium and every
positive trajectory in it converges to that equilibrium. Applying Theorem~\ref{thm:shahguo} directly
would first require exhibiting a complex-balanced state for the given rates, here for instance
$a = c = 1$, $b = (\kappa_1/\kappa_2)^{1/2}$, $d = \kappa_3/\kappa_4$, $e = \kappa_3/(\kappa_5 b)$;
Theorem~\ref{thm:main} needs only the structural hypotheses.
\end{example}

\begin{example}[A network with a critical siphon]\label{ex:logistic}
Consider $A \underset{\kappa_2}{\overset{\kappa_1}{\rightleftharpoons}} 2A$, with $\dot a = \kappa_1 a - \kappa_2 a^2$.
Here $n = 2$, $\ell = 1$, $s = 1$, so $\delta = 0$, and the network is weakly reversible. Theorem~\ref{thm:main}
gives convergence of every positive trajectory to $\kappa_1/\kappa_2$, which is elementary for this
logistic equation. We include it because it has a critical siphon and no global flow on $\R$, which
matters for some of the statements in \texttt{crnt-lean} discussed in Section~\ref{sec:prior}. The set $\{A\}$ is a siphon (every
reaction producing $A$ consumes $A$), and there is no nonzero conservation law, so it is a critical
siphon in the sense of \texttt{crnt-lean}. Moreover, from any $a(0) < 0$ the solution
$a(t) = \kappa_1 a_0 e^{\kappa_1 t}/\bigl(\kappa_1 + \kappa_2 a_0 (e^{\kappa_1 t} - 1)\bigr)$ tends to
$-\infty$ as $t$ increases to $t_* = \kappa_1^{-1}\log\bigl(1 + \kappa_1/(\kappa_2 |a_0|)\bigr)$, so
there is no global forward flow of the vector field on all of $\R$.
\end{example}

\begin{example}[The hypotheses matter]\label{ex:hypotheses}
(1) $A \xrightarrow{\kappa} B$ has $n = 2$, $\ell = 1$, $s = 1$, hence $\delta = 0$, but is not weakly
reversible. It has no positive equilibrium, and every positive trajectory converges to the boundary point
$(0, a_0 + b_0)$.

(2) $2A \underset{\kappa_2}{\overset{\kappa_1}{\rightleftharpoons}} A + B$,
$A \underset{\kappa_4}{\overset{\kappa_3}{\rightleftharpoons}} B$ is weakly reversible with $n = 4$,
$\ell = 2$ and $s = 1$, hence $\delta = 1$. Complex balance at the complexes $2A$ and $A$ requires
$b/a = \kappa_1/\kappa_2$ and $b/a = \kappa_3/\kappa_4$, so the system is complex balanced if and only if
$\kappa_1\kappa_4 = \kappa_2\kappa_3$. For other rates neither Theorem~\ref{thm:shahguo} nor
Theorem~\ref{thm:main} applies.
\end{example}

Of these, only Example~\ref{ex:cycle} is formalized, for all positive rate constants: the Lean theorem
\lean{DZGAC.Examples.cycle\_\allowbreak global\_\allowbreak stability} applies the main theorem to Shah
and Guo's network \lean{GAC.Sanity.cycle}, with weak reversibility proved in
\lean{cycle\_\allowbreak weaklyReversible} and deficiency zero in \lean{cycle\_\allowbreak deficiencyZero}.
The bound $s \ge 2$ in the latter comes from \texttt{crnt-lean}'s \lean{deficiencyZero\_\allowbreak of\_\allowbreak minor},
applied to the $2 \times 2$ minor of the reactions $A \to B$, $B \to C$ and the species $A$, $B$, whose
determinant is $1$; the Lean proof certifies $\delta = 0$ from $n = 3$, $\ell \ge 1$ and this minor,
without computing $\ell$ or $S$. That the cycle is not reversible and not detailed balanced for any
rates is proved by Shah and Guo (\lean{GAC.Sanity.\allowbreak cycle\_\allowbreak not\_\allowbreak reversible},
\lean{GAC.Sanity.\allowbreak cycle\_\allowbreak not\_\allowbreak detailedBalanced}). The description of the equilibria and the explicit formula for $\bar x$ in Example~\ref{ex:cycle},
and Examples~\ref{ex:two-classes}--\ref{ex:hypotheses}, are not formalized.

\subsection{Where the hypotheses are used}\label{sec:hypotheses}

Deficiency zero is used only in Step~1, through Lemma~\ref{lem:dz-rows}(c): it forces the row space of
the stoichiometric matrix to fill the row space of the incidence matrix, so that the differences
$\log b_{y'} - \log b_y$ prescribed by a positive kernel vector $b$ can be realized as
$\langle y' - y, p\rangle$. Example~\ref{ex:hypotheses}(2) shows that complex balance can fail when
$\delta = 1$: the two prescribed ratios are compatible only for special rates. Weak reversibility is
used in Step~1 to obtain a positive kernel vector, and in Step~2 to translate the hypothesis; in
Steps~3 and~4 it is not a hypothesis but a consequence of complex balance (Lemma~\ref{lem:cb-wr}),
needed there to apply the persistence theorem. Positivity of the rate constants is used throughout.
Example~\ref{ex:hypotheses}(1) shows that deficiency zero alone does not suffice.

Persistence is what separates global convergence from the classical local statement. The descent
argument of Lemma~\ref{lem:descent} needs positivity along the trajectory, a speed bound and a positive
cluster point; Corollary~\ref{cor:container} provides all three by confining the trajectory to a compact
subset of $\Rpos$. Without such confinement the Horn--Jackson function alone does not exclude
$\omega$-limit points on the boundary of the positive orthant \cite{SM00}, near which the dissipation can
be arbitrarily small; BitMiracle discuss an example in which the dissipation tends to zero near a
boundary equilibrium \cite[Section~5.2]{BitMiracle26}.

\subsection{Prior formalizations and how we searched}\label{sec:prior}

We searched on 5~December~2026. On GitHub, repository search for ``deficiency zero'' and
``deficiency-zero'' and code search for \lean{deficiencyZero} in Lean files; on arXiv, full-text search for
\texttt{"deficiency zero" lean}, \texttt{"deficiency zero" formalization}, \texttt{"complex balanced" Lean}
and \texttt{"reaction network" "Lean 4"}. The three \texttt{"deficiency zero"} and \texttt{"complex balanced"}
queries returned no arXiv results. We found the following.

\begin{itemize}[leftmargin=1.5em]
\item \texttt{crnt-lean} \cite{CRNTLean}, at the commit we use, proves the deficiency zero theorem's
  existence and uniqueness of a complex-balanced equilibrium in each positive class
  (\lean{CRNT.\allowbreak Network.\allowbreak deficiencyZeroTheorem}). For a system with a positive
  complex-balanced state it also proves: existence of a global forward solution from every positive
  state, as the orbit of a semiflow it constructs
  (\lean{omegaLimit\_\allowbreak relEntropy\_\allowbreak const\_\allowbreak of\_\allowbreak absorbed},
  \leanpath{CRNT/Theorems/DeficiencyOne/ExistenceDynamical.lean}, line~59); convergence of every global
  forward solution from a positive state of the class of a complex-balanced equilibrium $x^*$ to $x^*$
  (\lean{complexBalanced\_\allowbreak trajectory\_\allowbreak converges},
  \leanpath{CRNT/Dynamics/GlobalAttractorTheorem.lean}, line~1725); and uniqueness of the positive
  equilibrium in each positive class
  (\lean{complexBalanced\_\allowbreak uniqueGlobalEquilibrium\_\allowbreak in\_\allowbreak class}, line~1767 of
  the same file). With the deficiency zero theorem these give conclusions (a)--(d) of
  Theorem~\ref{thm:main-precise} for weakly reversible deficiency-zero networks, in \texttt{crnt-lean}'s
  representation of networks. The library's test file \leanpath{test/SemanticCorrespondence.lean}
  combines existence and convergence for a complex-balanced class in one theorem
  (\lean{SemanticAudit.\allowbreak complexBalanced\_\allowbreak exists\_\allowbreak convergent\_\allowbreak solution},
  line~11); we did not find a theorem stating the deficiency-zero combination. The test files record
  only the three standard axioms for the convergence theorem (\leanpath{test/FieldMapAudit.lean},
  lines~2153--2155) and for the test theorem (\leanpath{test/SemanticCorrespondence.lean},
  lines~286--288); we found no such record for the existence and uniqueness theorems and have not
  checked their axioms. The library also proves existence together with convergence of the constructed
  orbit for weakly reversible networks with a positive complex-balanced state and a positive start in
  its class under further hypotheses, for instance a single linkage class
  (\lean{singleLinkageClass\_\allowbreak gac\_\allowbreak unconditional},
  \leanpath{CRNT/Persistence/StronglyEndotacticConsequences.lean}, line~111), and, with the
  complex-balanced state supplied by the deficiency zero theorem, for deficiency-zero networks without
  critical siphons (\lean{gac\_\allowbreak of\_\allowbreak deficiencyZero\_\allowbreak decide},
  \leanpath{CRNT/Decision/PersistenceCertified.lean}, line~56). Its global attractor theorem
  \lean{CRNT.Network.complexBalanced\_\allowbreak globalAttractor}
  (\leanpath{CRNT/Dynamics/GlobalAttractorTheorem.lean}, line~1624) is stated for every global
  mass-action flow on the whole concentration space $\R^d$ (\lean{IsMassActionFlow},
  \leanpath{CRNT/Dynamics/GlobalPermanence.lean}, lines~32--37), and so says nothing about networks for
  which no such flow exists, such as Example~\ref{ex:logistic}. For local behaviour,
  \lean{complexBalanced\_\allowbreak locallyExponentiallyStable\_\allowbreak in\_\allowbreak class}
  (\leanpath{CRNT/Equilibria/ComplexBalanceLinearStability.lean}, line~1147) gives local exponential
  stability of a complex-balanced equilibrium within its class for weakly reversible networks, which
  implies the Lyapunov stability in Corollary~\ref{cor:stability}(a); and
  \lean{CRNT.\allowbreak Network.\allowbreak omegaLimit\_\allowbreak eq\_\allowbreak singleton\_\allowbreak of\_\allowbreak local}
  (\leanpath{CRNT/Theorems/DeficiencyZero/AsymptoticStability.lean}, line~469) gives an $\omega$-limit
  statement for positive starts in the class of $x^*$ whose relative entropy is below every coordinate of
  $x^*$. Unqualified names here are in the namespace \lean{CRNT.Network}, and all line numbers refer to
  commit \lean{7386777}.
\item According to its documentation, the \texttt{atlas-lean} repository \cite{AtlasLean} proves
  existence and uniqueness of the positive equilibrium in each class for weakly reversible
  deficiency-zero networks, and local asymptotic stability relative to the class; the same documentation
  states that global convergence from arbitrary positive initial states is not claimed. We did not check
  these files for \lean{sorry}.
\item The Shah--Guo development \cite{ShahGuo26} proves Theorem~\ref{thm:shahguo} and does not mention
  deficiency.
\item A Rocq repository titled as a formalization of the deficiency zero theorem
  (\url{https://github.com/CharlesCNorton/crndefzero-verified}) contained a single file with a descriptive
  header and no definitions or proofs.
\item The two arXiv results for \texttt{"reaction network" "Lean 4"} concern stochastic mass-action systems
  \cite{PDZL26} and computation with reaction networks \cite{Ripple26}.
\end{itemize}
On this basis, the conclusions of Theorem~\ref{thm:main} were already derivable in \texttt{crnt-lean}
by combining the theorems above, although we did not find the combination stated as one theorem.
Theorem~\ref{thm:main} states it in the representation of OpenAI, BitMiracle and Shah and Guo, and its
convergence part rests on their proof, through OpenAI's persistence theorem and the descent argument,
rather than on \texttt{crnt-lean}'s. The searches are not exhaustive.

\subsection{Limitations}\label{sec:limitations}

\begin{itemize}[leftmargin=1.5em]
\item The deficiency zero theorem also says that a deficiency-zero network that is not weakly reversible
  has no positive equilibrium and no positive periodic orbit for any rates. That half is not part of Theorem~\ref{thm:main}.
\item Only mass-action kinetics with constant rates is covered, and only positive initial states.
\item As explained in Section~\ref{sec:intro}, Theorem~\ref{thm:main} and Corollary~\ref{cor:stability}
  inherit the status of the upstream persistence proof, which has been machine checked but, to our
  knowledge, not refereed.
\end{itemize}

\section*{Code availability}

The Lean~4 development of Section~\ref{sec:formal} is publicly available at
\url{https://github.com/hllqkb/deficiency-zero-gac} under the Apache License~2.0 and will be included with the
arXiv version as ancillary files. The version described here is tagged \lean{v1.0}. Its Lean
sources are those of commit \lean{8921d6b}, which the run of Section~\ref{sec:verification} checked,
and are unchanged in \lean{v1.0}.
Section~\ref{sec:verification} gives the commands that reproduce the check. The file
\leanpath{docs/PAPER_MAPPING.md}, added to the repository with this version of the paper, gives the
location of every declaration in Table~\ref{tab:corr}.

{\small The Lean code and a first draft of this paper were written with Claude (Anthropic). The authors
checked the definitions and statements, rely on Lean's kernel for the formal proofs, and take full
responsibility for the content.\par}


\end{document}